\ifx\XeTeXrevision\undefined\pdfoutput=1\fi
\documentclass[10pt,twocolumn]{article}

\usepackage[margin=0.70in]{geometry}
\usepackage{amsmath,amssymb,amsthm}
\usepackage{graphicx}
\usepackage{booktabs}
\usepackage{multirow}
\usepackage{algorithm}
\usepackage{algpseudocode}
\usepackage{hyperref}
\usepackage{xcolor}
\usepackage{microtype}
\usepackage{caption}

\hypersetup{
  colorlinks=true,
  linkcolor=blue!60!black,
  citecolor=blue!60!black,
  urlcolor=blue!60!black
}

\newtheorem{theorem}{Theorem}
\newtheorem{lemma}{Lemma}

\theoremstyle{definition}

\newif\ifanonymous
\anonymousfalse

\title{\Large\bfseries The Convexity Law of Prefix Caching: The Price of Prefix-Closure,\\ Throughput--Tail-Latency Tradeoffs, and Competitive Eviction}

\ifanonymous
\author{Anonymous Author(s)}
\else
\author{
  Yuyang Zhang\\
  Chengdu University of Technology\\
  \texttt{https://github.com/OdeenChang}
}
\fi

\date{}

\begin{document}
\maketitle

\begin{abstract}
In LLM prefix caching, recomputing a missing KV block at depth $d$ incurs prefill cost $c(d) = \alpha + \beta d$: cumulative prefix cost $F(s) = \alpha s + \frac{\beta}{2}s^2$ is strictly convex in $s$, making missing-suffix recomputation $F(L) - F(s)$ strictly concave in $s$ and evicted tail length $x = L - s$. Governed by $\rho(L) = \beta L/(2\alpha)$, this duality raises a core question: even for an omniscient offline oracle, how much unavoidable recomputation does prefix-closure impose? First, we prove a tight \textbf{Offline-Optimal Price of Prefix-Closure} (Theorem~1): prefix-closure is free at $\beta=0$ ($\mathrm{OPT}_{\mathrm{PC}}=\mathrm{OPT}_{\mathrm{GT}}$), yet incurs a tight $\Theta(1+\rho(L))$ worst-case penalty for $\beta>0$, lower-bounded by $1+\frac{\beta(L-1)}{2\alpha}$ (within $\varepsilon$ from empty cache) and upper-bounded by $\mathrm{OPT}_{\mathrm{PC}} \le (1+\frac{\beta(L_{\max}-1)}{\alpha})\mathrm{OPT}_{\mathrm{GT}}$. Second, for disjoint trajectories we prove a \textbf{Concave-Tail Conservation Law} (Theorem~2): uniform tail eviction minimizes maximum first-return cost $C_{\max}$ while maximizing aggregate compute (up to $(2-1/m)\times$ LRU as $\rho\to\infty$), whereas gap-tolerant head eviction reverses both to $(1/m)\times$ compute and $(1/m^2)\times C_{\max}$ as $\rho\to\infty$. Third, we prove an explicit $\frac{k}{2} + \frac{\beta}{4\alpha}k(k-2)$ competitive lower bound for \texttt{Radix-LRU}, \texttt{Radix-RR}, and pinned \texttt{Gap-SIEVE} ($k\ge 6$, Theorem~3), and prove exact-min \textbf{Adaptive-Prefix-Landlord (\texttt{APL})} is $\frac{M_{\max}}{r_{\min}}k$-competitive under pinning and batch eviction (Theorem~4). Exact MILP sweeps, 1.26B real KV accesses, 20-seed CRN queues, and RTX~5060 Qwen2.5-7B runs validate our bounds; both \texttt{Gap-APL} variants beat \texttt{LRU} in CSR across all six \texttt{freeinference}/\texttt{chutes} settings (full: $+11.79$~pp at 16k, $-39.6\%$ TurnP99 at 64k; no-ghost: $+12.30$~pp at 16k).
\end{abstract}

\section{Introduction}
\label{sec:intro}
Modern Large Language Model (LLM) serving engines such as vLLM~\cite{kwon2023vllm}, SGLang~\cite{zheng2024sglang}, and Mooncake~\cite{qin2025mooncake} rely on \emph{prefix caching}: retaining Key-Value (KV) tensor blocks across turns so that multi-turn dialogues, coding agents, and shared system prompts bypass redundant prefill computation. As context lengths reach 128K--262K tokens and concurrent agent trajectories saturate GPU HBM, eviction decisions govern both prefill compute savings and serving stability.

Recent empirical studies exposed three striking phenomena in prefix caching:
\begin{enumerate}
  \item \textbf{Traditional heuristics struggle against LRU, while shallow eviction unlocks large compute savings.} Liu et~al.~\cite{liu2026fancyeviction} (\texttt{PrefixSim}) evaluated 14+ classical heuristics on 20B+ production tokens, showing that \texttt{S3-FIFO}~\cite{yang2023s3fifo}, \texttt{SIEVE}~\cite{zhang2024sieve}, and LFU rarely outperform plain \texttt{LRU}, and demonstrating depth-weighted shallow-block eviction (including contiguous shallow eviction in modified vLLM and \texttt{PartialNode RandomCompute}). Independently, \texttt{AsymCache}~\cite{shi2026asymcache} realized non-contiguous KV reuse via Multi-Segment Attention (MSA) kernels and position-aware eviction.
  \item \textbf{Uniform tail eviction targets tail latency.} Pan et~al.~\cite{pan2026rrevict} (\texttt{RR-Evict}) showed that \texttt{LRU} wipes entire idle agent histories at once and proposed evicting small tail chunks round-robin across idle trajectories to reduce open-loop P99 TTFT.
  \item \textbf{Transient bursts trigger persistent degradation.} Huang and Liu~\cite{huang2026bursts} showed in real serving engines that under closed-loop Little's Law feedback, burst-induced recomputation inflates per-turn response time $R$ and active session concurrency $N$, locking servers into metastable cache-thrashing collapse even after the burst ends.
\end{enumerate}

While these systems demonstrated shallow-first eviction, tail-chunk spreading, and metastable collapse empirically, a foundational theoretical question remained open:
\begin{quote}
\emph{Even if an eviction algorithm knows the entire future request sequence, how much unavoidable recomputation cost does enforcing prefix-closure impose?}
\end{quote}

\paragraph{Key Insight: Convex Prefix Cost vs.\ Concave Suffix Recomputation.}
Recomputing a missing KV block at 0-based prefix depth $d$ incurs Transformer prefill cost $c(d) = \alpha + \beta d$, combining position-invariant projection/FFN work ($\alpha$) with causal self-attention over the $d$ preceding blocks ($\beta d$). Consequently, the cumulative prefill cost of a prefix $[0, s]$ is $F(s) = \alpha s + \frac{\beta}{2}s^2$, which is \emph{strictly convex} in $s$ whenever $\beta > 0$. Conversely, recomputing a missing suffix $[s, L]$ costs $F(L) - F(s) = (\alpha + \beta L)x - \frac{\beta}{2}x^2$ as a function of evicted tail length $x = L - s$, which is \emph{strictly concave} in both $s$ and $x$. This convexity/concavity duality governs both offline architectural limits and online eviction behavior:

\paragraph{Contributions.}
\begin{itemize}
  \item \textbf{Tight Offline-Optimal Price of Prefix-Closure (Theorem~\ref{thm:closure}):} We prove that under unit weights ($\beta=0$), prefix-closed and gap-tolerant offline optima coincide identically ($\mathrm{OPT}_{\mathrm{PC}} = \mathrm{OPT}_{\mathrm{GT}}$) via a two-pass single-block Belady reduction. For $\beta > 0$, enforcing prefix-closure incurs a tight worst-case $\Theta(1 + \rho(L))$ recomputation penalty: universally upper-bounded by $\mathrm{OPT}_{\mathrm{PC}}(\sigma) \le (1 + \frac{\beta(L_{\max}-1)}{\alpha})\mathrm{OPT}_{\mathrm{GT}}(\sigma)$ and lower-bounded by $1 + \frac{\beta(L-1)}{2\alpha}$ (exact from a shared warmed state, and within arbitrary $\varepsilon>0$ from an empty cache). We verify both directly via exact MILP solvers on 500 random prefix trees, the worst-case family, and fixed production slices sweeping $\beta/\alpha$.
  \item \textbf{Concave-Tail Conservation Law \& Head Reversal (Theorem~\ref{thm:convexity}):} For $m\ge 2$ disjoint homogeneous idle trajectories with $\beta>0$ and $B \in (0, mL)$, uniform tail eviction (\texttt{Tail-RR}) uniquely minimizes maximum first-return cost $C_{\max}$ while uniquely \emph{maximizing} aggregate compute---reaching $(2 - 1/m)\times$ \texttt{LRU} as $\rho \to \infty$. Under gap-tolerant caching, uniform shallow-head eviction (\texttt{Head-RR}) reverses both metrics to $(1/m)\times$ aggregate compute and $(1/m^2)\times C_{\max}$ as $\rho \to \infty$ ($(2m-1)\times$ separation against \texttt{Tail-RR}).
  \item \textbf{Per-Policy Competitive Lower Bounds \& \texttt{APL} Upper Bound (Theorems~\ref{thm:lower}--\ref{thm:upper}):} On a shared-system-prompt branching tree, we give explicit state-invariant proofs of an exact $\frac{k}{2} + \frac{\beta}{4\alpha}k(k-2)$ post-warmup competitive lower bound for \texttt{Radix-LRU} and hit-refreshed \texttt{Radix-RR} (even $k\ge 4$), and for multi-block pinned \texttt{Gap-SIEVE} (even $k\ge 6$, via a 2-phase periodic invariant), while empirically measuring \texttt{S3-FIFO} ($19{,}726.5\times$ at $k=128, \beta/\alpha=5$). We then design \textbf{Adaptive-Prefix-Landlord (\texttt{APL})}, combining Young's Landlord~\cite{young1994greedydual,young2002landlord} with a 2-float adaptive reuse estimator and bounded $O(k)$ ghost FIFO under a single fixed default configuration. Theorem~\ref{thm:upper} proves that exact-min \texttt{Gap-APL} achieves a cost-independent $\frac{M_{\max}}{r_{\min}}k$ competitive ratio under multi-block pinning and batch eviction.
  \item \textbf{Large-Scale Trace, Exact MILP, Closed-Loop CRN, Ablation, and Real-GPU Validation:} Across 1.26B real KV block accesses on four production traces (\texttt{freeinference}, \texttt{chutes}, \texttt{Mooncake-Conv}, \texttt{Mooncake-Tool}), only the two \texttt{Gap-APL} variants (\texttt{Gap-APL} and no-ghost \texttt{Gap-APL(nG)}, $S=128$ sampled) strictly exceed \texttt{Radix-LRU} in CSR across all six \texttt{freeinference} and \texttt{chutes} settings (full \texttt{Gap-APL}: $+11.79$~pp CSR at 16k and $-39.6\%$ TurnP99 at 64k on \texttt{freeinference}, $61.18\%/67.09\%/69.61\%$ on \texttt{chutes}; \texttt{Gap-APL(nG)}: $+12.30$~pp at \texttt{freeinference} 16k), while full \texttt{Gap-APL} additionally beats fixed \texttt{Gap-Landlord} on all 14/14 configurations. A 3-stage component ablation isolates the EWMA and ghost tradeoffs, 20-seed CRN closed-loop simulations with no-burst controls isolate burst-triggered metastability and \texttt{RR-Evict} P99 reversal, and RTX~5060 Qwen2.5-7B runs confirm $c(d)$ ($R^2=0.99979$) and Theorem~\ref{thm:convexity}'s wall-clock ordering.
\end{itemize}

\section{Formal Model and Architectural Regimes}
\label{sec:model}
Consider a KV-block prefix cache holding at most $k \in \mathbb{Z}_{>0}$ fixed-size blocks (e.g., 16 tokens/block in vLLM/\texttt{PrefixSim}~\cite{liu2026fancyeviction} or 512 tokens/block in Mooncake~\cite{qin2025mooncake}). Requests arrive sequentially as root-to-leaf paths $r_t = (v_0, v_1, \dots, v_{L_t - 1})$ in a prefix tree $\mathcal{T}$ of maximum path length $L_{\max} = \max_t L_t \le k$, where node $v_d$ uniquely encodes the prefix $(v_0, \dots, v_d)$ at 0-based depth $d$. Serving $r_t$ requires all $L_t$ blocks of $r_t$ to reside simultaneously in the cache (\emph{serving-pin constraint}): blocks in $r_t \cap S_{t-1}$ cannot be evicted while allocating room for $r_t$'s misses~\cite{liu2026fancyeviction}.

\paragraph{Depth-Weighted Prefill Cost.}
Following Transformer prefill FLOP scaling and \texttt{PrefixSim}~\cite{liu2026fancyeviction}, recomputing a missing block at 0-based depth $d$ incurs cost:
\begin{equation}
  c(d) = \alpha + \beta d, \qquad \alpha > 0, \quad \beta \ge 0.
  \label{eq:cost}
\end{equation}
For a trajectory of length $L$, define the dimensionless \textbf{Quadratic Dominance Ratio}:
\begin{equation}
  \rho(L) \triangleq \frac{\beta L}{2\alpha},
  \label{eq:rho}
\end{equation}
the ratio of quadratic attention work ($\frac{\beta}{2}L^2$) to linear projection/FFN work ($\alpha L$). Under \texttt{PrefixSim}'s \texttt{qwen3coder30b\_blksz\_16} profile ($\alpha=865, \beta=2$), a 16K-token prompt has $\rho(1024) = 1.18$, while a 262K-token coding trajectory ($L=16{,}374$ blocks) reaches $\rho = 18.93$.

\paragraph{Two Cache Regimes.}
\begin{itemize}
  \item \textbf{Regime I (Prefix-Closed / Radix Cache):} Used by standard vLLM and SGLang~\cite{kwon2023vllm,zheng2024sglang}. The resident set $S_t \subseteq \mathcal{T}$ must stay prefix-closed ($u \in S_t \implies \mathrm{parent}(u) \in S_t$), so only resident leaves may be evicted. Matching stops at the first miss $h_t = \min\{d : v_d \notin S_{t-1}\}$, costing $\sum_{d=h_t}^{L_t-1} c(d)$.
  \item \textbf{Regime II (Gap-Tolerant / Non-Contiguous Cache):} Enabled by Multi-Segment Attention (\texttt{AsymCache}~\cite{shi2026asymcache}) and modeled in \texttt{PrefixSim}~\cite{liu2026fancyeviction}. Any subset $S_t \subseteq \mathcal{T}$ with $|S_t| \le k$ is feasible; missing blocks are recomputed at cost $\sum_{d : v_d \notin S_{t-1}} c(d)$ and stitched with resident deeper blocks.
\end{itemize}
We measure prefill compute efficiency via the \textbf{Compute-Saving Ratio} $\mathrm{CSR} = \frac{\sum_t \mathrm{saved}_t}{\sum_t \mathrm{total}_t}$ and returning-session recomputation tail via \textbf{Multi-Turn P99 Recomputation} (\texttt{TurnP99}), while reporting end-to-end queueing TTFT and GPU wall-clock time separately where directly measured.

\section{Theoretical Analysis}
\label{sec:theory}

We begin with our headline structural result characterizing the exact worst-case cost of enforcing prefix-closure for omniscient offline caching.

\begin{lemma}[Unit-Cost Equivalence of Regimes~I and~II]
\label{lem:unit}
Under unit block costs ($\beta = 0$, $c(d) \equiv \alpha$), for every capacity $k \ge 1$ and every prefix-tree request sequence $\sigma = (r_1, \dots, r_N)$ with $L_t \le k$ starting from any prefix-closed initial cache $S_0$ (in particular $S_0 = \emptyset$),
\begin{equation}
  \mathrm{OPT}_{\mathrm{PC}}^{(1)}(\sigma) = \mathrm{OPT}_{\mathrm{GT}}^{(1)}(\sigma).
\end{equation}
\end{lemma}

\begin{proof}
Expand each multi-block request $r_t = (v_{t,0}, v_{t,1}, \dots, v_{t, L_t-1})$ (ordered strictly shallow-to-deep, depth $0$ to $L_t - 1$) into a two-pass single-block sequence of length $2L_t$:
\begin{align*}
  \tilde{\sigma}_t &= \big(v_{t,0}, \dots, v_{t, L_t-1},\; v_{t,0}, \dots, v_{t, L_t-1}\big), \\
  \tilde{\sigma} &= \tilde{\sigma}_1 \circ \dots \circ \tilde{\sigma}_N.
\end{align*}
Any valid pinned multi-block Gap-Tolerant schedule on $\sigma$ holds all blocks of $r_t$ simultaneously at the end of Pass~1 of $\tilde{\sigma}_t$ and incurs zero misses during Pass~2, so the single-block offline optimum satisfies $\mathrm{OPT}_{\mathrm{single}}^{(1)}(\tilde{\sigma}) \le \mathrm{OPT}_{\mathrm{GT}}^{(1)}(\sigma)$.

Conversely, run classical single-block Belady's MIN policy $\mathcal{B}_{\mathrm{single}}$ on $\tilde{\sigma}$ from $S_0$, breaking ties among blocks never accessed again ($\mathrm{next} = +\infty$) by evicting strictly deeper blocks first (largest depth first, then deterministic ID). We verify two invariants:
\begin{itemize}
  \item \emph{Serving-pin feasibility \& Gap-Tolerant optimality:} During Pass~1 of $\tilde{\sigma}_t$, every block of $r_t$ currently in cache (whether previously resident or just loaded in Pass~1) has its next single-block access \emph{inside} $\tilde{\sigma}_t$ (either later in Pass~1 or in Pass~2), whereas every cached block $w \notin r_t$ has its next access strictly \emph{after} $\tilde{\sigma}_t$ (or $+\infty$). Because $|r_t| \le k$, whenever a miss in Pass~1 requires an eviction from a full cache, at least one resident block $w \notin r_t$ exists; hence $\mathcal{B}_{\mathrm{single}}$ never evicts any block of $r_t$ during Pass~1. Consequently, $r_t \subseteq S_t$ holds upon completing Pass~1, Pass~2 incurs zero misses, and $\mathcal{B}_{\mathrm{single}}$ induces a valid pinned Gap-Tolerant schedule on $\sigma$ with the exact same miss count. By optimality of Belady's MIN for single-block caching, $\mathrm{Cost}(\mathcal{B}_{\mathrm{single}}, \tilde{\sigma}) = \mathrm{OPT}_{\mathrm{single}}^{(1)}(\tilde{\sigma}) = \mathrm{OPT}_{\mathrm{GT}}^{(1)}(\sigma)$.
  \item \emph{Prefix-closure preservation:} Induct on single-block steps inside $\tilde{\sigma}_t$, assuming $S_{t-1}$ is prefix-closed. Loading missing blocks of $r_t$ in shallow-to-deep order $v_{t,0},\dots,v_{t,L_t-1}$ never introduces a node without its parent. Whenever Pass~1 evicts a victim from $S_{\mathrm{cur}} \setminus r_t$, consider any $u \in S_{\mathrm{cur}} \setminus r_t$ with a resident child $v \in S_{\mathrm{cur}}$. Because $r_t$ is a root-to-leaf path, $v \notin r_t$ as well. Every future request containing $v$ also contains $u$, so either: (i) $v$'s next batch $t''$ is strictly later than $u$'s next batch $t'$; (ii) $t'' = t' < \infty$, in which case $u$ strictly precedes $v$ in Pass~1 of $\tilde{\sigma}_{t'}$ (shallow-to-deep order); or (iii) $t'' = t' = \infty$, in which case our tie-breaker orders deeper $v$ ahead of $u$. In every case, $\mathcal{B}_{\mathrm{single}}$ evicts $v$ strictly before $u$, keeping the cache prefix-closed at every step.
\end{itemize}
Thus $\mathcal{B}_{\mathrm{single}}$ is feasible in Regime~I, yielding $\mathrm{OPT}_{\mathrm{PC}}^{(1)}(\sigma) \le \mathrm{Cost}(\mathcal{B}_{\mathrm{single}}, \tilde{\sigma}) = \mathrm{OPT}_{\mathrm{GT}}^{(1)}(\sigma) \le \mathrm{OPT}_{\mathrm{PC}}^{(1)}(\sigma)$.
\end{proof}

\begin{theorem}[Tight Offline-Optimal Price of Prefix-Closure]
\label{thm:closure}
Under depth-linear prefill cost $c(d) = \alpha + \beta d$ ($\alpha > 0, \beta \ge 0$):
\begin{enumerate}
  \item \textbf{Universal Upper Bound:} For every capacity $k \ge 1$ and every finite prefix-tree request sequence $\sigma$ with maximum path length $L_{\max} \le k$ (starting from any prefix-closed initial state, including $S_0 = \emptyset$ and all-hit sequences),
  \begin{align}
    \mathrm{OPT}_{\mathrm{PC}}(\sigma)
      &\le \left(1 + \frac{\beta(L_{\max} - 1)}{\alpha}\right) \mathrm{OPT}_{\mathrm{GT}}(\sigma) \nonumber\\
      &= \left(1 + 2\rho(L_{\max}) - \frac{\beta}{\alpha}\right) \mathrm{OPT}_{\mathrm{GT}}(\sigma).
    \label{eq:closure_ub}
  \end{align}
  \item \textbf{Matching Lower Bound:} For every capacity $k \ge 3$ and prefix length $2 \le L \le k - 1$: (a) starting from a shared warmed prefix-closed state $S_{\mathrm{warm}}$ of size $k$, there exists for every $R \ge 1$ a finite sequence $\sigma_R$ with $L_{\max} = L$ satisfying
  \begin{equation}
    \frac{\mathrm{OPT}_{\mathrm{PC}}(\sigma_R \mid S_{\mathrm{warm}})}{\mathrm{OPT}_{\mathrm{GT}}(\sigma_R \mid S_{\mathrm{warm}})} \ge 1 + \frac{\beta(L - 1)}{2\alpha} = 1 + \rho(L) - \frac{\beta}{2\alpha};
    \label{eq:closure_lb_warm}
  \end{equation}
  and (b) starting from an empty cache $S_0 = \emptyset$, for every $\varepsilon > 0$ there exists a finite sequence $\sigma$ with $L_{\max} = L$ satisfying
  \begin{equation}
    \frac{\mathrm{OPT}_{\mathrm{PC}}(\sigma)}{\mathrm{OPT}_{\mathrm{GT}}(\sigma)} \ge 1 + \frac{\beta(L - 1)}{2\alpha} - \varepsilon.
    \label{eq:closure_lb}
  \end{equation}
\end{enumerate}
Hence the worst-case Price of Prefix-Closure is tightly characterized as $\Theta(1 + \rho(L_{\max}))$ to within a constant factor of $2$.
\end{theorem}

\begin{proof}
\emph{Upper Bound:} Let $M^*(\sigma)$ be the minimum number of unit-cost misses on $\sigma$. By Lemma~\ref{lem:unit}, the prefix-closed policy $\mathcal{B}_{\mathrm{single}}$ incurs exactly $M^*(\sigma)$ misses, each of cost at most $c(L_{\max} - 1) = \alpha + \beta(L_{\max} - 1)$, so $\mathrm{OPT}_{\mathrm{PC}}(\sigma) \le (\alpha + \beta(L_{\max} - 1)) M^*(\sigma)$. Conversely, any Gap-Tolerant policy incurs at least $M^*(\sigma)$ misses, each costing at least $c(0) = \alpha$, so $\mathrm{OPT}_{\mathrm{GT}}(\sigma) \ge \alpha M^*(\sigma)$. Combining both inequalities yields~\eqref{eq:closure_ub} (including the all-hit case $M^*(\sigma) = 0$).

\emph{Lower Bound:} Let $M = k - L \ge 1$. Construct one deep chain $P = (v_0, \dots, v_{L-1})$ of length $L$ and $M + 1$ depth-0 blocks $a_0, \dots, a_M$ (cost $\alpha$ each). Define the shared warmed prefix-closed cache $S_{\mathrm{warm}} = P \cup \{a_0, \dots, a_{M-1}\}$ ($|S_{\mathrm{warm}}| = k$), which is reached from $S_0 = \emptyset$ by the exact warmup prefix $W = (P, a_0, \dots, a_{M-1})$ of cost $C_{\mathrm{warm}} = \sum_{i=0}^{L-1}(\alpha + \beta i) + M\alpha$. Fix $T = (M+1)\lceil 2 + \beta(L-1)/\alpha \rceil$, and let $\sigma_R$ consist of $R \ge 1$ rounds, each issuing $T$ cyclic requests to $a_M, a_0, \dots, a_{M-1}$ (starting with the missing block $a_M$) followed by one request to $P$.
\begin{itemize}
  \item \textbf{Upper bound on $\mathrm{OPT}_{\mathrm{GT}}$:} Starting from $S_{\mathrm{warm}}$ (missing only one shallow block $a_j$, initially $a_M$), when $a_j$ arrives in a round, $\mathrm{OPT}_{\mathrm{GT}}$ evicts only the root $v_0$ of $P$ (paying $\alpha$ to load $a_j$); now $\{v_1,\dots,v_{L-1}, a_0,\dots,a_M\}$ ($k$ blocks) all fit, so the remaining $T-1$ shallow requests hit. When $P$ returns, $\mathrm{OPT}_{\mathrm{GT}}$ recomputes only $v_0$ (cost $\alpha$) and evicts one shallow block, returning to a symmetric state holding $P$ plus $M$ shallow blocks. Thus each round costs exactly $2\alpha$, giving $\mathrm{OPT}_{\mathrm{GT}}(\sigma_R \mid S_{\mathrm{warm}}) \le 2\alpha R$ and $\mathrm{OPT}_{\mathrm{GT}}(W \circ \sigma_R) \le C_{\mathrm{warm}} + 2\alpha R$.
  \item \textbf{Lower bound on $\mathrm{OPT}_{\mathrm{PC}}$:} Entering any round immediately after $P$ was served (or from $S_{\mathrm{warm}}$ in round~1), at most $M$ shallow blocks are resident alongside $P$. If $\mathrm{OPT}_{\mathrm{PC}}$ keeps all $L$ blocks of $P$ throughout the $T$ shallow requests, only $M$ slots hold $M+1$ cyclic items, incurring at least $\lfloor T/(M+1)\rfloor \ge 2 + \beta(L-1)/\alpha$ shallow misses (cost $\ge 2\alpha + \beta(L-1)$). Otherwise, $\mathrm{OPT}_{\mathrm{PC}}$ evicts at least one block of $P$ during the phase; by prefix-closure, the leaf $v_{L-1}$ must be evicted (cost $\ge \alpha + \beta(L-1)$ when $P$ returns), and because at most $M$ shallow blocks were resident entering the round while all $M+1$ are requested, at least one shallow miss (cost $\ge \alpha$) also occurs. Hence every round costs at least $2\alpha + \beta(L-1)$, giving $\mathrm{OPT}_{\mathrm{PC}}(\sigma_R \mid S_{\mathrm{warm}}) \ge R(2\alpha + \beta(L-1))$ and $\mathrm{OPT}_{\mathrm{PC}}(W \circ \sigma_R) \ge C_{\mathrm{warm}} + R(2\alpha + \beta(L-1))$.
\end{itemize}
Dividing yields~\eqref{eq:closure_lb_warm} exactly for every $R \ge 1$; for empty-cache start on $W \circ \sigma_R$, choosing $R$ sufficiently large absorbs $C_{\mathrm{warm}}$ and yields~\eqref{eq:closure_lb} for any $\varepsilon > 0$.
\end{proof}

Next, we quantify the exact compute vs.\ worst-case per-return latency tradeoff across homogeneous idle trajectories in both regimes.

\begin{theorem}[Concave-Tail Conservation Law \& Regime Reversal]
\label{thm:convexity}
Consider $m \ge 2$ homogeneous idle trajectories of continuous length $L > 0$ whose KV blocks are \emph{pairwise disjoint} (no shared prefix blocks across trajectories), under cost density $c(u) = \alpha + \beta u$ on $u \in [0, L]$ with $\alpha > 0, \beta > 0$, from which a non-degenerate budget $B \in (0, mL)$ must be evicted before all $m$ trajectories return once. Let $C_i$ denote the direct first-return recomputation cost of trajectory $i$ caused by this eviction, and $C_{\max} = \max_{i=1}^m C_i$.
\begin{enumerate}
  \item \textbf{Regime~I (Prefix-Closed Concave-Tail Penalty):} Let trajectory $i$ retain prefix $[0, s_i]$ (evicting tail length $x_i = L - s_i \in [0, L]$ with $\sum_{i=1}^m x_i = B$). The per-trajectory recomputation cost $C_{\mathrm{tail}}(x_i) = (\alpha + \beta L)x_i - \frac{\beta}{2}x_i^2$ is \emph{strictly concave} in $x_i$ (and in $s_i$), and the aggregate cost is
  \begin{equation}
    C_{\mathrm{tot}}(s_1,\dots,s_m) = \alpha B + \frac{\beta}{2}\!\left(mL^2 - \sum_{i=1}^m s_i^2\right).
  \end{equation}
  Over all feasible Prefix-Closed allocations, $C_{\mathrm{tot}}$ is strictly minimized by extreme corner eviction (\texttt{LRU}: at most one $s_i \in (0,L)$) and uniquely maximized by uniform tail eviction $x_i = B/m$ (\texttt{Tail-RR} / \texttt{RR-Evict}), which simultaneously minimizes $C_{\max}$. For $B = L$:
  \begin{equation}
    \frac{C_{\mathrm{tot}}^{\mathrm{Tail\text{-}RR}}}{C_{\mathrm{tot}}^{\mathrm{LRU}}} = \frac{1 + \rho(2 - 1/m)}{1 + \rho} \xrightarrow{\rho \to \infty} 2 - \frac{1}{m}.
  \end{equation}
  \item \textbf{Regime~II (Gap-Tolerant Convex-Head Reversal):} Evicting shallow head $[0, x_i]$ incurs strictly \emph{convex} cost $C_{\mathrm{head}}(x_i) = \alpha x_i + \frac{\beta}{2}x_i^2$. Uniform head eviction $x_i = L/m$ (\texttt{Head-RR}, $B = L$) uniquely minimizes both $C_{\mathrm{tot}}$ and $C_{\max}$, yielding $C_{\mathrm{tot}}^{\mathrm{Head\text{-}RR}} = \alpha L(1 + \rho/m)$ and $C_{\max}^{\mathrm{Head\text{-}RR}} = \frac{\alpha L}{m}(1 + \rho/m)$, with exact ratios (and attention-dominated $\rho \to \infty$ limits):
  \begin{align}
    \frac{C_{\mathrm{tot}}^{\mathrm{Tail\text{-}RR}}}{C_{\mathrm{tot}}^{\mathrm{Head\text{-}RR}}}
      &= \frac{C_{\max}^{\mathrm{Tail\text{-}RR}}}{C_{\max}^{\mathrm{Head\text{-}RR}}}
       = \frac{1 + \rho(2 - 1/m)}{1 + \rho/m} \nonumber\\
      &\xrightarrow{\rho \to \infty} 2m - 1, \\
    \frac{C_{\mathrm{tot}}^{\mathrm{LRU}}}{C_{\mathrm{tot}}^{\mathrm{Head\text{-}RR}}}
      &= \frac{1 + \rho}{1 + \rho/m} \xrightarrow{\rho \to \infty} m, \\
    \frac{C_{\max}^{\mathrm{LRU}}}{C_{\max}^{\mathrm{Head\text{-}RR}}}
      &= \frac{m(1 + \rho)}{1 + \rho/m} \xrightarrow{\rho \to \infty} m^2.
  \end{align}
\end{enumerate}
\end{theorem}

\begin{proof}
Integrating $c(u) = \alpha + \beta u$ over $[L - x_i, L]$ gives $C_{\mathrm{tail}}(x_i) = (\alpha + \beta L)x_i - \frac{\beta}{2}x_i^2$, with $C_{\mathrm{tail}}''(x_i) = -\beta < 0$. Summing over $i$ yields $C_{\mathrm{tot}} = \alpha B + \frac{\beta}{2}(mL^2 - \sum s_i^2)$. Because $s \mapsto s^2$ is strictly convex and $B \in (0, mL)$ is non-degenerate, Bauer's Maximum Principle places the global minimum of $C_{\mathrm{tot}}$ exclusively at extreme vertices of $\{s \in [0,L]^m : \sum s_i = mL - B\}$, whereas Jensen's inequality places the unique global maximum at $s_i = L - B/m$. Since $C_{\mathrm{tail}}(x_i)$ strictly increases in $x_i$, $\min \max_i C_{\mathrm{tail}}(x_i)$ is also uniquely attained at $x_i = B/m$. (Note that $C_{\max}$ cannot be replaced by nearest-rank P99 in general: for $m=100, B=L$, \texttt{LRU} leaves 99 trajectories untouched so its nearest-rank P99 is $0$, whereas \texttt{Tail-RR} has positive P99.) For (2), $C_{\mathrm{head}}(x_i) = \int_0^{x_i} (\alpha+\beta u)\,du = \alpha x_i + \frac{\beta}{2}x_i^2$ is strictly convex ($C_{\mathrm{head}}'' = \beta > 0$), so Jensen's inequality implies $x_i = B/m$ uniquely minimizes both $C_{\mathrm{tot}}$ and $C_{\max}$. Substituting $B=L$ and dividing gives all ratios directly.
\end{proof}

\paragraph{Shared-Prefix Scope and Closed-Loop Consequence.}
Theorem~\ref{thm:convexity} requires pairwise disjoint KV blocks so that evicting $x_i$ blocks from each trajectory frees $\sum_i x_i = B$ distinct physical blocks (if trajectories share a common prefix, evicting a shared head block frees only one physical slot while triggering recomputation on multiple trajectories---a shared-system-prompt regime analyzed separately in Theorem~\ref{thm:lower}). In a closed-loop server with prefill service rate $\mu_{\mathrm{FLOP}}$, per-turn recomputation cost $\bar{C}$, session arrival rate $\lambda_{\mathrm{session}}$ (sessions/s), mean $\bar{T}$ turns/session, and think time $Z$ between consecutive turns (with immediate exit after the final turn, so a $T$-turn session incurs $T - 1$ think intervals), stable steady-state Little's Law concurrency is $N = \lambda_{\mathrm{turn}}\bar{R} + \lambda_{\mathrm{session}}(\bar{T} - 1)Z$~\cite{huang2026bursts}, where $\lambda_{\mathrm{turn}} = \bar{T}\lambda_{\mathrm{session}}$ (turns/s) is the turn processing rate. \texttt{Tail-RR}'s concave-tail compute inflation directly raises GPU utilization $\lambda_{\mathrm{turn}}\bar{C}/\mu_{\mathrm{FLOP}}$ and queueing wait $\bar{R}$, which can erase or even reverse \texttt{Tail-RR}'s open-loop tail-latency advantage in end-to-end P99 TTFT (Section~\ref{sec:closedloop}).

We now turn to online competitive analysis, proving that depth-oblivious eviction policies suffer quadratic blowup in $k$ and $\beta/\alpha$ whereas bounded adaptive Landlord remains cost-independent.

\begin{theorem}[Quadratic Competitive Blowup of Depth-Oblivious Policies]
\label{thm:lower}
Under cost $c(i) = \alpha + \beta i$, each of: (i) \texttt{Radix-LRU} and (ii) hit-refreshed \texttt{Radix-RR} (round-robin over idle leaves re-enqueued to the queue tail on hit) for every even capacity $k = 2d \ge 4$, and (iii) multi-block pinned \texttt{Gap-SIEVE}~\cite{zhang2024sieve} (FIFO list tail-to-head with 1-bit \texttt{visited} flag and scanning \texttt{hand}, regardless of intra-request insertion order) for every even capacity $k = 2d \ge 6$, incurs asymptotic competitive ratio
\begin{equation}
  \mathrm{CR}(\mathcal{A}) \ge \frac{k}{2} + \frac{\beta}{4\alpha}k(k - 2) = \Omega\!\left(k + \frac{\beta}{\alpha}k^2\right),
\end{equation}
even against Prefix-Closed $\mathrm{OPT}_{\mathrm{PC}}$.
\end{theorem}

\begin{proof}
Construct a shared-system-prompt branching tree with: (i) a shared root chain $R = (r_0,\dots,r_{d-1})$ of length $d = k/2$; (ii) $m = d - 1$ distinct single-block leaves $h_1,\dots,h_m$ attached to $r_{d-1}$ at depth $d$ (cost $\alpha + \beta d$ each); and (iii) two depth-0 blocks $a, b$ (cost $\alpha$). After warming with $(R, h_1),\dots,(R, h_m), a$, repeat $P$ phases; in phase $t \ge 1$ ($s_t = b$ for odd $t$, $s_t = a$ for even $t$), issue the $(m+2)$-request cycle:
\[
  s_t,\; (R, h_1),\; (R, h_2),\; \dots,\; (R, h_m),\; s_t.
\]
$\mathrm{OPT}_{\mathrm{PC}}$ pins $R$ ($d$ slots) and $h_1,\dots,h_m$ ($d-1$ slots), alternating $a \leftrightarrow b$ in the single remaining slot for exact post-warmup cost $\alpha$ per phase.

\emph{(i) \texttt{Radix-LRU} (1-phase invariant):} At the start of phase $t$, cache holds $R \cup \{h_1,\dots,h_m, s_{t-1}\}$ with leaves ordered oldest-to-newest $(h_1,\dots,h_m, s_{t-1})$. Request $s_t$ misses ($\alpha$) and evicts $h_1$; each $(R, h_j)$ pins $R$, misses on $h_j$ ($\alpha+\beta d$), and evicts $h_{j+1}$ (with $(R, h_m)$ evicting $s_{t-1}$). The trailing hit on $s_t$ refreshes $s_t$ to MRU at cost $0$, restoring $(h_1,\dots,h_m, s_t)$. Per-phase cost is $\alpha + m(\alpha + \beta d)$.

\emph{(ii) Hit-refreshed \texttt{Radix-RR} (1-phase invariant):} Maintain the leaf FIFO queue front-to-back as $[h_1,\dots,h_m, s_{t-1}]$. Request $s_t$ pops $h_1$ and enqueues $s_t$; each $(R, h_j)$ pops $h_{j+1}$ (and $s_{t-1}$ for $j=m$) and enqueues $h_j$. The trailing hit on $s_t$ re-enqueues $s_t$ to the back, restoring $[h_1,\dots,h_m, s_t]$ with identical per-phase cost $\alpha + m(\alpha+\beta d)$.

\emph{(iii) Multi-block pinned \texttt{Gap-SIEVE} ($k \ge 6$, 2-phase periodic invariant):} List items oldest-to-newest with `(id, visited)`. Because $k \ge 6$ implies $m = d - 1 \ge 2$, the warmup $(R, h_1),\dots,(R, h_m), a$ hits $R$ at least once, establishing $R(1)$ regardless of intra-request insertion order (whereas at $k=4, m=1$, $R$ is touched only once and stays $R(0)$ under prefix-order insertion). Thus after warmup, the list contains $R(1)$ alongside $h_1(0),\dots,h_m(0), a(0)$ with \texttt{hand} at the oldest entry. In phase~$1$ ($s_1=b$), $b$ clears $R$'s visited bits, evicts $h_1$, and appends $b(0)$; $(R,h_1)\dots(R,h_m)$ restore $R(1)$, evict $h_2,\dots,h_m, a$, and leave \texttt{hand} at $b$; trailing hit $b$ sets $b(1)$. In phase~$2$ ($s_2=a$), $a$ clears $b(1)\to b(0)$ and evicts $h_1$; $(R,h_1)\dots(R,h_m)$ evict $h_2,\dots,h_m, a$, placing \texttt{hand} at $h_1$; trailing $a$ misses ($\alpha$) and evicts $h_1$. From phase $t=3$ onward, verify the exact 2-phase invariant: before every odd phase $2q+1$ ($s=b$), the list holds $R(1), b(1), h_2(0),\dots,h_m(0), a(0)$ with \texttt{hand} at $h_2$: leading $b$ hits ($0$, keeping $b(1)$), $(R,h_1)\dots(R,h_m)$ miss on all $m$ leaves (evicting $h_2,\dots,h_m, a$ and landing \texttt{hand} at $h_1$), and trailing $b$ hits ($0$), costing $m(\alpha+\beta d)$ and leaving $R(1), b(1), h_1(0),\dots,h_m(0)$ with \texttt{hand} at $h_1$. In the subsequent even phase $2q+2$ ($s=a$), leading $a$ misses ($\alpha$, evicting $h_1$), $(R,h_1)\dots(R,h_m)$ miss on all $m$ leaves (evicting $h_2,\dots,h_m, a$ and landing \texttt{hand} at $h_1$), and trailing $a$ misses again ($\alpha$, evicting $h_1$), costing $2\alpha + m(\alpha+\beta d)$ and restoring the exact odd-phase invariant. Across every 2-phase pair, \texttt{Gap-SIEVE} pays $2(\alpha + m(\alpha+\beta d))$ against $\mathrm{OPT}_{\mathrm{PC}}$'s $2\alpha$.

Taking $P \to \infty$ absorbs the constant warmup cost $C_{\mathrm{cold}}$ and gives $\frac{\alpha + m(\alpha+\beta d)}{\alpha} = \frac{k}{2} + \frac{\beta}{4\alpha}k(k-2)$ for all three policies.
\end{proof}

\begin{theorem}[Cost-Independent Competitiveness of Exact-Min \texttt{Gap-APL}]
\label{thm:upper}
Consider exact-minimum \texttt{Gap-APL} in Regime~II, where upon every load or hit of block $u$ at depth $d_u$, its Landlord credit is refreshed to $m_u \cdot c(d_u)$ with $r_{\min} \le m_u \le M_{\max}$ ($0 < r_{\min} \le M_{\max}$), and $m_u$ is non-decreasing upon cache hits. Even under multi-block serving pinning ($L_t \le k$) and batch eviction before loading (Algorithm~\ref{alg:apl}), for every request sequence $\sigma$ and every $(\alpha, \beta)$:
\begin{equation}
  \mathrm{Cost}_{\mathrm{Gap\text{-}APL}}(\sigma) \le \frac{M_{\max}}{r_{\min}} \cdot k \cdot \mathrm{OPT}_{\mathrm{GT}}(\sigma) + \mathrm{const}.
\end{equation}
\end{theorem}

\begin{proof}
Define virtual remaining credit $\mathrm{cr}(u) \triangleq \max(0, \mathrm{key}(u) - L_{\mathrm{clk}}) \in [0, M_{\max} c(d_u)]$ for $u \in \mathrm{ALG}$ and $\mathrm{cr}(u) \triangleq 0$ for $u \notin \mathrm{ALG}$, with non-negative potential
\begin{equation}
  \Phi \triangleq \frac{k}{r_{\min}} \sum_{u \in \mathrm{OPT}} \!\big(M_{\max} c(d_u) - \mathrm{cr}(u)\big) + \frac{k-1}{r_{\min}} \sum_{u \in \mathrm{ALG}} \mathrm{cr}(u).
\end{equation}
For each multi-block request $r_t$ ($|r_t| \le k$), first let $\mathrm{OPT}$ execute its evictions and loads so that $r_t \subseteq \mathrm{OPT}$ and $|\mathrm{OPT}| \le k$: each $\mathrm{OPT}$ eviction gives $\Delta\Phi \le 0$, and each $\mathrm{OPT}$ load of $q$ increases $\Phi$ by at most $\frac{M_{\max}}{r_{\min}}k \cdot c(d_q)$. Next, let $q_{\mathrm{miss}} = |r_t \setminus \mathrm{ALG}|$ be the number of misses for $\mathrm{ALG}$, and consider the batch eviction loop (\texttt{while} $|\mathrm{ALG}| + q_{\mathrm{miss}} > k$ before loading misses; Algorithm~\ref{alg:apl}). Because all $q_{\mathrm{miss}} \ge 1$ missing blocks of $r_t$ lie in $\mathrm{OPT} \setminus \mathrm{ALG}$ while $|\mathrm{OPT}| \le k$, at every loop iteration we have: (i) $a \triangleq |\mathrm{ALG} \cap \mathrm{OPT}| \le k - q_{\mathrm{miss}} \le k - 1$; and (ii) $|\mathrm{ALG} \setminus \mathrm{OPT}| = |\mathrm{ALG}| - a > (k - q_{\mathrm{miss}}) - a \ge 0$, hence $|\mathrm{ALG} \setminus \mathrm{OPT}| \ge 1$. Moreover, every $u \in \mathrm{ALG} \setminus \mathrm{OPT}$ satisfies $u \notin r_t$ (as $r_t \subseteq \mathrm{OPT}$) and is therefore \emph{unpinned}. Advancing $L_{\mathrm{clk}}$ by $\delta = \min_{v \in \mathrm{ALG} \setminus r_t} \mathrm{cr}(v)$ decreases $\mathrm{cr}(u)$ by the full $\delta$ for every $u \in \mathrm{ALG} \setminus \mathrm{OPT}$, and by $\delta_u \in [0, \delta]$ for every $u \in \mathrm{ALG} \cap \mathrm{OPT}$:
\begin{align}
  \Delta \Phi &= \frac{1}{r_{\min}} \sum_{u \in \mathrm{ALG} \cap \mathrm{OPT}} \delta_u - \frac{k-1}{r_{\min}}|\mathrm{ALG} \setminus \mathrm{OPT}|\,\delta \nonumber\\
              &\le \frac{a - (k-1)\cdot 1}{r_{\min}}\delta \le 0,
\end{align}
since $a \le k - 1$ (valid identically for both batch and one-by-one eviction). Evicting the zero-credit victim gives $\Delta\Phi = 0$. Subsequently loading each miss $q \in r_t \setminus \mathrm{ALG} \subseteq \mathrm{OPT}$ pays $c(d_q)$ and sets $\mathrm{cr}(q) = m_q c(d_q) \ge r_{\min} c(d_q)$, giving $\Delta\Phi = -\frac{m_q}{r_{\min}} c(d_q) \le -c(d_q)$, so $\Delta\mathrm{ALG} + \Delta\Phi \le 0$. Finally, on each hit $q \in r_t \cap \mathrm{ALG} \subseteq \mathrm{OPT}$, $m_q$ is non-decreasing so $\Delta\mathrm{cr}(q) \ge 0$ and $\Delta\Phi = -\frac{\Delta\mathrm{cr}(q)}{r_{\min}} \le 0$. Telescoping over $\sigma$ completes the proof.
\end{proof}

\section{Adaptive-Prefix-Landlord (\texttt{APL})}
\label{sec:algo}
Pure \texttt{Landlord} ($m_u \equiv 1$) guarantees $k$-competitiveness, yet real LLM traces exhibit drastically different single-turn pollution rates: on coding/agent gateways (\texttt{freeinference}, \texttt{Mooncake}), many long one-shot prompts are never reused and pollute a cost-weighted cache if granted full credit $c(d)$; on conversational proxies (\texttt{chutes}), turn-0 prompts exhibit high continuation rates, so static admission filters prematurely drop active sessions.

\texttt{Adaptive-Prefix-Landlord (\texttt{APL})} addresses both extremes with a \textbf{single fixed default configuration} (zero workload-specific tuning) via a 2-float self-correcting expected-value credit heuristic and a bounded $O(k)$ FIFO ghost queue $\mathcal{G}$ (Algorithm~\ref{alg:apl}):
\begin{itemize}
  \item \textbf{Online Self-Correcting Feedback:} \texttt{APL} maintains EWMA reuse-rate estimates $\hat{p}_{\mathrm{new}}$ (for blocks admitted unverified) and $\hat{p}_{\mathrm{ver}}$ (for verified blocks) using fixed smoothing $\eta = 2^{-11}$. Upon evicting $v$, its binary reuse outcome $\mathbb{I}[\mathrm{hits}(v) \ge 1]$ updates $\hat{p}_{\mathrm{new}}$ or $\hat{p}_{\mathrm{ver}}$, and $v$ enters $\mathcal{G}$. If an evicted block reappears in $\mathcal{G}$ (\emph{ghost rescue}), \texttt{APL} nudges $\hat{p}_{\mathrm{new}} \leftarrow (1-\eta)\hat{p}_{\mathrm{new}} + \eta$, counteracting over-filtering.
  \item \textbf{Bounded Multiplier:} Unverified blocks receive discounted credit $\hat{r}\cdot c(d)$ with $\hat{r} = \mathrm{clamp}(\hat{p}_{\mathrm{new}}/\max(0.05,\hat{p}_{\mathrm{ver}}), r_{\min}, 1.0)$ ($r_{\min}=0.08$). Verified blocks (hits or ghost rescues) receive $\min(M_{\max}, 1 + 0.2\ln(1+\mathrm{hits})) \cdot c(d)$ ($M_{\max}=2.0$). Because $m_u \in [0.08, 2.0]$ is bounded and non-decreasing on hits, exact-min \texttt{Gap-APL} satisfies Theorem~\ref{thm:upper} with factor $25k$, invariant to $(\alpha, \beta)$ and $L$.
  \item \textbf{Unified Algorithm Across Scales:} Every experiment uses the exact same Algorithm~\ref{alg:apl} credit, EWMA, and ghost rules ($\eta=2^{-11}, r_{\min}=0.08, M_{\max}=2.0$); only victim selection adapts to simulation scale: exact min-heap in Theorem~\ref{thm:lower}'s adversarial verifier (Figure~\ref{fig:adv}a), $S=128$ single-block sampling in the closed-loop queue (Figure~\ref{fig:metastab}), and $S=128$ micro-batch-16 sampling (matching \texttt{PrefixSim}'s batched \texttt{evict\_n}) for 1.26B-block production traces (Table~\ref{tab:main}). \texttt{Radix-APL} maintains an exact prefix-tree leaf min-heap using \textbf{Parallel-Decay}: all blocks of $r_t$ are anchored at $r_t$'s $L_{\mathrm{clk}}$ without resetting parent leases upon child eviction. As Section~\ref{sec:ablation} shows, resetting parent keys on child eviction causes a \emph{Zombie-Tail Effect} where dead trajectories linger for $\Theta(L^2)$ clock ticks; Parallel-Decay eliminates this pathology ($+3.3$ to $+6.4$~pp CSR).
\end{itemize}

\begin{algorithm}[t]
\caption{Adaptive-Prefix-Landlord (\texttt{APL})}
\label{alg:apl}
\small
\begin{algorithmic}[1]
\State \textbf{State:} Cache $\mathcal{C}$ (cap.\ $k$), bounded FIFO ghost ID set $\mathcal{G}$ (cap.\ $k$, stores IDs only), clock $L_{\mathrm{clk}} \leftarrow 0$, EWMAs $\hat{p}_{\mathrm{new}} \leftarrow 0.5, \hat{p}_{\mathrm{ver}} \leftarrow 0.9$, fixed defaults $\eta = 2^{-11}, r_{\min} = 0.08, M_{\max} = 2.0$.
\Function{ServeRequest}{$r_t = (b_0, \dots, b_{L-1})$}
  \State Probe and pin resident blocks of $r_t$; $\mathrm{needed} \leftarrow |\mathcal{C}| + \mathrm{misses} - k$.
  \While{$\mathrm{needed} > 0$}
    \State Select unpinned victim $v$ with min $\mathrm{key}[v]$ (leaf min-heap in \texttt{Radix-APL}; exact-min in Thm.~\ref{thm:upper}; $S{=}128$ sample in \texttt{Gap-APL}).
    \State $L_{\mathrm{clk}} \leftarrow \max(L_{\mathrm{clk}}, \mathrm{key}[v])$.
    \State $y \leftarrow \mathbb{I}[\mathrm{hits}[v] \ge 1]$; update $\hat{p}_{\mathrm{new}}$ (if $\mathrm{unv}[v]=1$) or $\hat{p}_{\mathrm{ver}}$ (if $\mathrm{unv}[v]=0$) with $\eta$.
    \State Evict $v$ from $\mathcal{C}$ (in \texttt{Radix-APL}, decrement parent's child count and push parent to leaf heap if it becomes a leaf, keeping its existing $\mathrm{key}$); push $v$ to $\mathcal{G}$; $\mathrm{needed} \leftarrow \mathrm{needed} - 1$.
  \EndWhile
  \State $\hat{r} \leftarrow \mathrm{clamp}(\hat{p}_{\mathrm{new}} / \max(0.05, \hat{p}_{\mathrm{ver}}), r_{\min}, 1.0)$. \Comment{snapshot for $r_t$}
  \State Order $I \leftarrow (L{-}1,\dots,0)$ in \texttt{Gap-APL}; $(0,\dots,L{-}1)$ in \texttt{Radix-APL}.
  \For{$i \in I$}
    \State $g \leftarrow (b_i \notin \mathcal{C}) \land (b_i \in \mathcal{G})$.
    \If{$g$} $\hat{p}_{\mathrm{new}} \leftarrow (1-\eta)\hat{p}_{\mathrm{new}} + \eta$. \Comment{affects $\hat{r}$ on $r_{t+1}$} \EndIf
    \If{$b_i \notin \mathcal{C}$}
      \State Insert $b_i$; $\mathrm{hits}[b_i] \leftarrow 0$ (ghost does not carry old counts); $\mathrm{unv}[b_i] \leftarrow 0$ \textbf{if} $g$ \textbf{else} $1$.
    \Else
      \State $\mathrm{hits}[b_i] \leftarrow \min(65000,\, \mathrm{hits}[b_i] + 1)$.
    \EndIf
    \State $\mathrm{ver} \leftarrow (b_i \text{ was hit}) \lor g$.
    \State $m \leftarrow \min(M_{\max}, 1 + 0.2\ln(1+\mathrm{hits}[b_i]))$ \textbf{if} $\mathrm{ver}$ \textbf{else} $\hat{r}$.
    \State $\mathrm{key}[b_i] \leftarrow L_{\mathrm{clk}} + m \cdot (\alpha + \beta i)$.
  \EndFor
  \State In \texttt{Radix-APL}: update parent child counts along $r_t$ (invalidating former leaf entries) and push $b_{L-1}$ to leaf heap if it has $0$ resident children.
\EndFunction
\end{algorithmic}
\end{algorithm}

\section{Evaluation}
\label{sec:eval}

\subsection{Setup and Bit-Exact Simulator Validation}
\label{sec:setup}
Our streaming C++20/OpenMP simulator uses \texttt{libzstd} and $O(k)$-memory flat hash maps across four public production traces totaling \textbf{1.26 billion KV block accesses}:
\begin{itemize}
  \item \textbf{Harvard \texttt{freeinference}}~\cite{liu2026fancyeviction}: 327,548 requests, 656.2M block accesses (16 tok/blk, max 16,374 blocks $\approx$ 262K ctx), coding/agent traffic; \texttt{qwen3coder30b\_blksz\_16} ($\alpha=865, \beta=2$).
  \item \textbf{Harvard \texttt{chutes}}~\cite{liu2026fancyeviction}: 515,817 requests, 603.6M block accesses (16 tok/blk, 139.5M unique blocks), chat/roleplay; same cost model ($\alpha=865, \beta=2$).
  \item \textbf{Mooncake \texttt{Conv} \& \texttt{Tool}}~\cite{qin2025mooncake}: 12,031 / 23,608 requests (512 tok/blk, max 247 blocks $\approx$ 126K ctx), MoE cost $\alpha=10, \beta=1$.
\end{itemize}
On \texttt{freeinference} at $k=16\mathrm{k}$ ($\alpha=865, \beta=2$), our simulator matches \texttt{PrefixSim}'s published \texttt{LRU} benchmark~\cite{liu2026fancyeviction} to four decimal places: hit ratio \textbf{61.07\%} (\texttt{0.6107}) and CSR \textbf{53.33\%} (\texttt{0.5333}). Moreover, \texttt{Radix-LRU} and \texttt{Gap-LRU} agree to $0.0000\%$ across all 14 configurations.

\subsection{Direct Exact-MILP Verification of Theorem~1}
\label{sec:milp}
\begin{figure*}[t]
  \centering
  \includegraphics[width=0.92\textwidth]{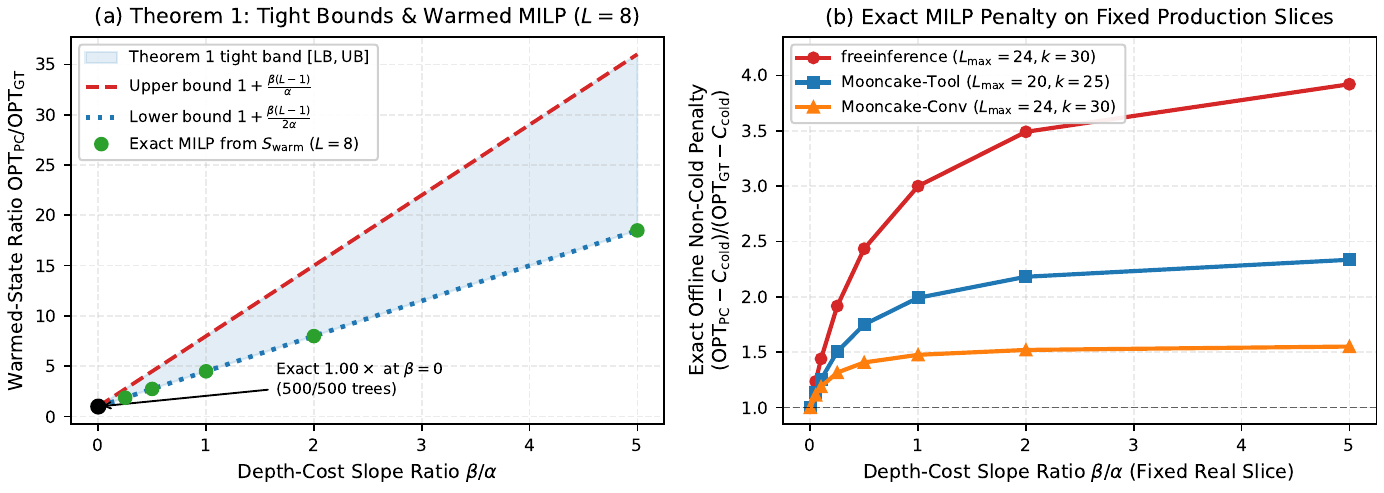}
  \caption{Direct exact-MILP verification of Theorem~\ref{thm:closure}. (a) From shared warmed state $S_{\mathrm{warm}}$ ($L=8, k=9$), exact MILP matches the lower bound $1+\frac{\beta(L-1)}{2\alpha}$ to $0.00\%$ across all $\beta/\alpha$ inside the tight factor-of-2 band $[\mathrm{LB}, \mathrm{UB}]$ and equals $1.00\times$ at $\beta=0$ (0/500 mismatches on random trees). (b) On fixed real production slices sweeping $\beta/\alpha$, exact non-cold capacity-miss penalty rises monotonically from $1.00\times$ to $3.92\times$ (\texttt{freeinference}), $2.33\times$ (\texttt{Mooncake-Tool}), and $1.55\times$ (\texttt{Mooncake-Conv}).}
  \label{fig:closure}
\end{figure*}

Because online \texttt{Radix-APL} vs.\ \texttt{Gap-APL} differences conflate policy mechanics with architectural constraints, we directly verify Lemma~\ref{lem:unit} and Theorem~\ref{thm:closure} via an exact Mixed-Integer Linear Program (HiGHS via \texttt{scipy.optimize.milp}, zero optimality gap) solving global $\mathrm{OPT}_{\mathrm{PC}}(\sigma)$ and $\mathrm{OPT}_{\mathrm{GT}}(\sigma)$ on \emph{identical} prefix-tree sequences:
\begin{enumerate}
  \item \textbf{Unit-Cost Equivalence ($\beta=0$):} Across 500 randomized prefix trees ($12$--$22$ nodes, depth up to $6$, $18$--$30$ requests), exact MILP $\mathrm{OPT}_{\mathrm{PC}}$, exact MILP $\mathrm{OPT}_{\mathrm{GT}}$, and our constructive $\mathcal{B}_{\mathrm{PC}}$ match identically with \textbf{0/500 mismatches}.
  \item \textbf{Worst-Case Tight Sandwich (Figure~\ref{fig:closure}a):} On Theorem~\ref{thm:closure}'s uncapped construction ($L \in \{4, 8, 12\}, k = L+1$) starting from the shared warmed state $S_{\mathrm{warm}} = P \cup \{a_0,\dots,a_{M-1}\}$ across $\beta/\alpha \in [0, 5]$, exact MILP matches the theoretical lower bound $1 + \frac{\beta(L-1)}{2\alpha}$ to $0.00\%$ across all 18 points (e.g., at $L=8, \beta/\alpha=1, R=5$: exact MILP $45/10 = \mathbf{4.50\times} = \mathrm{LB}$, UB $8.00\times$; at $L=12, \beta/\alpha=5, R=3$: exact MILP $171/6 = \mathbf{28.50\times} = \mathrm{LB}$, UB $56.00\times$), and starting from $S_0 = \emptyset$ on $W \circ \sigma_R$ confirms $\mathrm{OPT}(W \circ \sigma_R) - C_{\mathrm{warm}} = \mathrm{OPT}(\sigma_R \mid S_{\mathrm{warm}})$ identically on all 18 points.
  \item \textbf{Fixed Production Slices Sweeping $\beta/\alpha$ (Figure~\ref{fig:closure}b):} We extract dense multi-turn prefix-tree slices from \texttt{freeinference} (coarsened 256-tok superblocks, $N=70, L_{\max}=24, k=30$), \texttt{Mooncake-Tool} ($N=80, L_{\max}=20, k=25$), and \texttt{Mooncake-Conv} ($N=80, L_{\max}=24, k=30$), fixing each trace and sweeping $\beta/\alpha$ from $0$ to $5$. At $\beta=0$, $\mathrm{OPT}_{\mathrm{PC}}/\mathrm{OPT}_{\mathrm{GT}} = \mathbf{1.0000\times}$ identically on all slices. As $\beta/\alpha$ rises to $5.0$, the exact offline non-cold capacity-miss ratio $(\mathrm{OPT}_{\mathrm{PC}}-C_{\mathrm{cold}})/(\mathrm{OPT}_{\mathrm{GT}}-C_{\mathrm{cold}})$ climbs monotonically to \textbf{3.92$\times$} on \texttt{freeinference} ($+2.59$~pp exact offline CSR gap), \textbf{2.33$\times$} on \texttt{Mooncake-Tool} ($+1.92$~pp), and \textbf{1.55$\times$} on \texttt{Mooncake-Conv} ($+2.06$~pp). Comparing exact MILP $\mathrm{OPT}_{\mathrm{GT}}$ against our heuristic \texttt{BeladyC} baseline confirms that \texttt{BeladyC} tracks the true optimum within $0.08$--$0.48$~pp CSR across all tested slices, justifying its use as an \emph{approximate compute-weighted offline baseline} at 1.26B-block scale.
\end{enumerate}

\subsection{Real-GPU Calibration and Theorem~2 Validation}
\label{sec:gpu}
\begin{figure*}[t]
  \centering
  \includegraphics[width=0.92\textwidth]{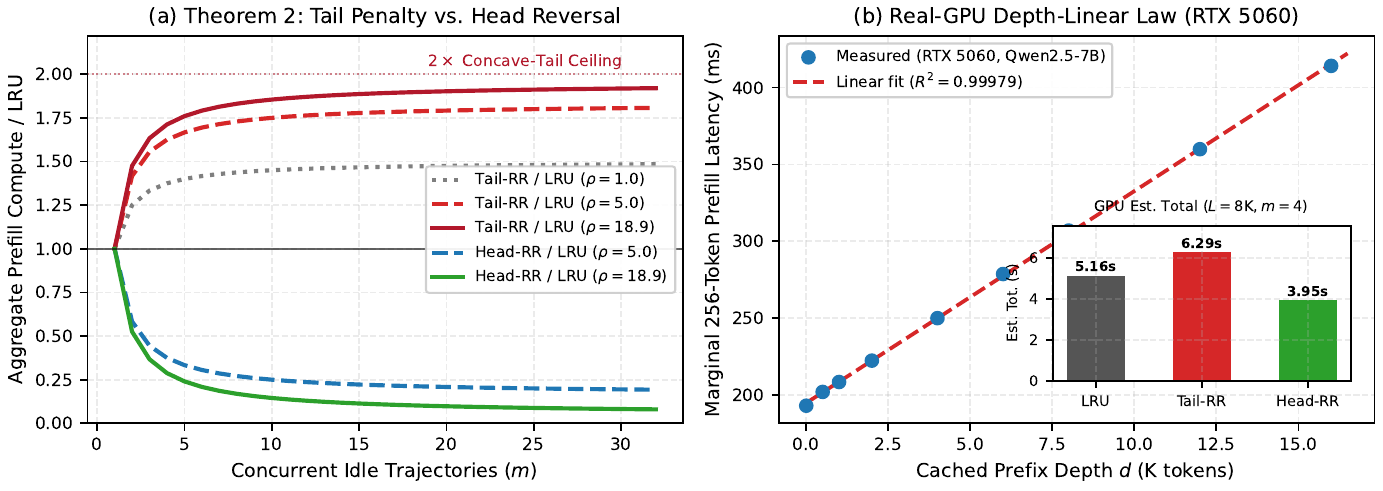}
  \caption{(a) Analytical Theorem~\ref{thm:convexity}: \texttt{Tail-RR} inflates aggregate compute up to $(2-1/m)\times$ \texttt{LRU}, whereas \texttt{Head-RR} reverses both total compute and $C_{\max}$. (b) Real RTX~5060 \texttt{Qwen2.5-7B-Instruct} measurements confirm $c(d)=\alpha+\beta d$ ($R^2=0.99979$) and Theorem~\ref{thm:convexity}'s estimated aggregate wall-clock ordering (\texttt{Tail-RR} $6.29\mathrm{s} >$ \texttt{LRU} $5.16\mathrm{s} >$ \texttt{Head-RR} $3.95\mathrm{s}$).}
  \label{fig:convexity}
\end{figure*}

We profiled a 28-layer \texttt{Qwen2.5-7B-Instruct} model (4-bit NF4 weights, \texttt{bf16} SDPA) on an NVIDIA RTX~5060 Laptop GPU via CUDA hardware events (Figure~\ref{fig:convexity}b):
\begin{enumerate}
  \item \textbf{Depth-Linear Law ($R^2 = 0.99979$):} Across all 9 measured prefix depths (median of repeated CUDA hardware-event timings, Figure~\ref{fig:convexity}b), marginal 256-token prefill latency is $192.82$ ($d{=}0$), $201.80$ ($512$), $208.25$ ($1024$), $222.18$ ($2048$), $249.86$ ($4096$), $278.58$ ($6144$), $306.89$ ($8192$), $359.88$ ($12288$), and $414.13$~ms ($16384$, $2.15\times$ slower). Ordinary least-squares regression over all 9 points yields $T_{256}(d) = 194.614 + 0.013472\,d$~ms ($R^2 = 0.99979$, crossover $14{,}446$ tokens).
  \item \textbf{Empirical Head-Recompute Stitching Fidelity:} Evicting prefix head $[0, 512)$ of a 2048-token prompt, causally recomputing $[0, 512)$, stitching onto cached $[512, 2048)$, and decoding token 2049 yields mean KV relative $L_2$ error $0.0075$ (max $0.0122$ across 28 \texttt{bf16} layers), next-token logit cosine similarity $0.999967$ (max logit abs.\ diff.\ $0.156$), and identical top-1 next token on the tested prompt.
  \item \textbf{Theorem~2 Wall-Clock Ordering ($m=4, L=8192$):} Using 2048-token chunked prefill with total eviction budget $B=8192$ tokens across $m=4$ homogeneous trajectories, we time a single representative return (median of 4 CUDA hardware-event repeats) and multiply by $4$ for \texttt{Tail-RR} and \texttt{Head-RR} to obtain estimated aggregate recomputation time: \texttt{LRU} takes \textbf{5,158.1~ms} (1 full-trajectory recomputation, representative per-return time $5{,}158.1$~ms); \texttt{Tail-RR} takes \textbf{6,292.5~ms} estimated aggregate time (\textbf{$1.22\times$ \texttt{LRU}}, representative per-return time $1{,}573.1$~ms); and \texttt{Head-RR} takes \textbf{3,950.5~ms} estimated aggregate time (\textbf{$0.77\times$ \texttt{LRU}}, representative per-return time $987.6$~ms---$5.2\times$ lower than \texttt{LRU}'s full recomputation and $1.59\times$ faster than \texttt{Tail-RR} in both metrics).
\end{enumerate}

\subsection{Multi-Scale Production Trace Benchmark}
\label{sec:traces}

\begin{table*}[t]
\centering
\caption{Compute-Saving Ratio (\textbf{CSR \%}) and Multi-Turn P99 Recomputation (\texttt{TurnP99}, M for Harvard traces, k for Mooncake) across 4 production traces (1.26B block accesses). \textbf{Bold} marks the best online policy per regime; \underline{underlined} marks the overall best online policy. \texttt{BeladyC*} denotes the approximate compute-weighted offline baseline. Both \texttt{Gap-APL} variants (\texttt{Gap-APL} and \texttt{Gap-APL(nG)}) strictly exceed \texttt{Radix-LRU} in CSR across all six \texttt{freeinference} and \texttt{chutes} settings.}
\label{tab:main}
\resizebox{\textwidth}{!}{%
\begin{tabular}{llccccccccccc}
\toprule
\multirow{2}{*}{\textbf{Trace}} & \multirow{2}{*}{\textbf{Cap.}} & \multicolumn{3}{c}{\textbf{Regime I: Prefix-Closed (vLLM/SGLang)}} & \multicolumn{6}{c}{\textbf{Regime II: Gap-Tolerant (\texttt{PrefixSim}/MSA)}} & \textbf{Approx.} \\
\cmidrule(lr){3-5} \cmidrule(lr){6-11} \cmidrule(lr){12-12}
& & \texttt{Radix-LRU} & \texttt{Radix-RR(16)} & \texttt{Radix-APL} & \texttt{S3-FIFO} & \texttt{SIEVE} & \texttt{GDSF-C} & \texttt{RandComp} & \texttt{Gap-APL(nG)} & \texttt{Gap-APL} & \texttt{BeladyC*} \\
\midrule
\multirow{3}{*}{\texttt{freeinf.}}
& 16k & 53.33 / 208.5M & 51.60 / 196.0M & \textbf{55.18} / 206.7M & 55.30 / 194.8M & 54.59 / 199.9M & 64.49 / 160.0M & 65.39 / 166.6M & \underline{\textbf{65.63}} / 163.0M & 65.12 / 169.2M & 72.70 / 143.9M \\
& 32k & 82.31 / 146.9M & 78.02 / 112.3M & \textbf{83.96} / 122.7M & 82.84 / 129.6M & 82.62 / 131.7M & 84.21 / 91.4M & 86.68 / 86.2M & \underline{\textbf{86.69}} / 85.0M & 86.65 / 87.4M & 90.64 / 58.3M \\
& 64k & 92.59 / 47.5M & 90.21 / 47.3M & \textbf{92.99} / 35.5M & 92.54 / 43.4M & 92.55 / 44.1M & 92.27 / 41.0M & 93.29 / 29.7M & 93.34 / 28.8M & \underline{\textbf{93.34}} / 28.7M & 94.58 / 15.7M \\
\midrule
\multirow{3}{*}{\texttt{chutes}}
& 16k & \textbf{59.98} / 12.83M & 54.25 / 11.87M & 59.93 / \textbf{11.40M} & 57.30 / 13.65M & 57.07 / 13.31M & 59.67 / 10.30M & 60.65 / 9.56M & 60.59 / 9.51M & \underline{\textbf{61.18}} / \textbf{9.17M} & 68.37 / 4.44M \\
& 32k & \textbf{66.82} / 5.88M & 62.34 / 7.12M & 66.30 / \textbf{5.48M} & 64.09 / 7.75M & 64.28 / 7.74M & 66.33 / 5.00M & 66.67 / 5.19M & 67.01 / 4.87M & \underline{\textbf{67.09}} / \textbf{4.86M} & 71.38 / 2.13M \\
& 64k & \textbf{69.35} / 3.65M & 66.71 / 4.68M & 69.17 / 3.68M & 68.15 / 4.94M & 68.02 / 5.28M & 69.35 / 3.06M & 69.28 / 3.62M & 69.61 / 3.31M & \underline{\textbf{69.61}} / 3.33M & 72.56 / 1.64M \\
\midrule
\multirow{4}{*}{\texttt{MC-Conv}}
& 2k & 2.13 / 15.0k & 2.81 / 13.5k & \textbf{6.26} / 12.0k & 4.71 / 13.5k & 2.75 / 14.8k & 4.40 / 12.8k & 4.05 / 13.0k & 5.56 / 11.8k & \underline{\textbf{6.32}} / 11.9k & 22.88 / 5.7k \\
& 4k & 4.91 / 14.8k & 6.37 / 12.2k & \textbf{9.48} / 11.6k & 9.50 / 12.2k & 5.31 / 13.5k & 10.26 / 9.7k & 9.16 / 10.7k & \underline{\textbf{10.56}} / 9.6k & 9.88 / 10.1k & 28.96 / 3.8k \\
& 8k & 13.78 / 12.2k & 11.88 / 9.7k & \textbf{15.22} / 9.8k & 15.55 / 10.5k & 9.17 / 12.2k & \underline{\textbf{17.33}} / 7.2k & 15.80 / 8.6k & 16.33 / 7.2k & 16.58 / 8.3k & 32.59 / 2.7k \\
& 16k & 21.72 / 10.1k & 19.77 / 6.7k & \textbf{23.92} / \textbf{5.1k} & 20.14 / 8.9k & 14.88 / 10.5k & \underline{\textbf{24.98}} / 5.0k & 24.19 / 5.4k & 22.81 / 6.2k & 24.71 / 5.3k & 32.81 / 2.7k \\
\midrule
\multirow{4}{*}{\texttt{MC-Tool}}
& 2k & 16.79 / 5.0k & 17.62 / 4.9k & \textbf{20.62} / 4.3k & 19.20 / 4.4k & 17.26 / 4.9k & 19.29 / 4.6k & 18.96 / 4.6k & 20.24 / 4.4k & \underline{\textbf{20.98}} / \textbf{4.3k} & 35.72 / 2.0k \\
& 4k & 19.49 / 4.6k & 21.26 / 4.0k & \textbf{23.86} / 3.6k & 23.93 / 3.8k & 19.75 / 4.4k & 24.96 / 3.3k & 23.92 / 3.5k & \underline{\textbf{24.99}} / 3.6k & 24.34 / 3.5k & 40.80 / 1.3k \\
& 8k & 28.11 / 3.0k & 26.76 / 3.2k & \textbf{29.88} / 2.4k & 29.23 / 2.7k & 23.32 / 3.8k & \underline{\textbf{31.50}} / 2.3k & 30.12 / 2.4k & 30.36 / 2.4k & 30.83 / 2.4k & 42.60 / 1.2k \\
& 16k & 35.28 / 2.0k & 33.59 / 2.2k & \textbf{37.23} / \textbf{1.7k} & 33.68 / 2.3k & 28.61 / 2.8k & \underline{\textbf{37.90}} / 1.7k & 37.19 / 1.8k & 36.19 / 1.8k & 37.73 / \textbf{1.7k} & 42.60 / 1.2k \\
\bottomrule
\end{tabular}%
}
\end{table*}

\begin{figure*}[t]
  \centering
  \includegraphics[width=0.94\textwidth]{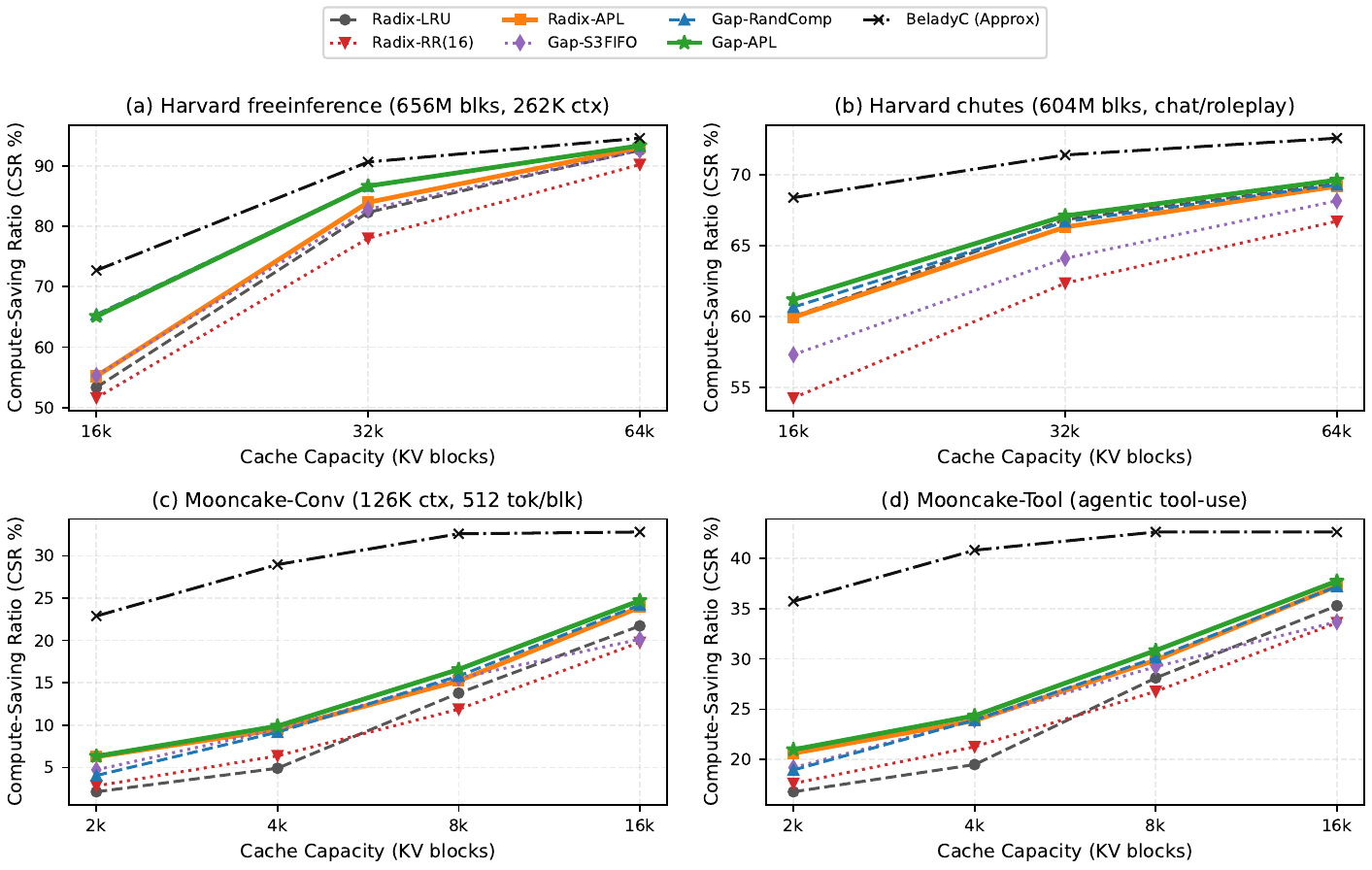}
  \caption{Compute-Saving Ratio (CSR \%) across 4 production traces (1.26B block accesses). Both \texttt{Gap-APL} variants (\texttt{Gap-APL} and \texttt{Gap-APL(nG)}, Table~\ref{tab:main}) strictly exceed \texttt{Radix-LRU} in CSR across all six \texttt{freeinference} and \texttt{chutes} settings.}
  \label{fig:main}
\end{figure*}

Table~\ref{tab:main} and Figure~\ref{fig:main} report all 14 (trace, capacity) benchmarks (14 online/offline policies, $\sim$51B block operations):
\begin{enumerate}
  \item \textbf{Concave-Tail Penalty in Production Traces:} \texttt{Radix-RR(16)} loses CSR relative to \texttt{Radix-LRU} across all moderately loaded points: $-1.73$ to $-4.29$~pp on \texttt{freeinference}, $-2.64$ to $-5.73$~pp on \texttt{chutes} (where it also raises \texttt{TurnP99} by $+21\%$ to $+28\%$ at 32k--64k), and $-1.35$ to $-1.95$~pp on Mooncake at 8k--16k.
  \item \textbf{Empirical Regime Gap vs.\ Context Depth:} Consistent with Theorem~\ref{thm:closure}'s $\Theta(1+\rho(L))$ scaling, the online CSR gap between \texttt{Radix-APL} and \texttt{Gap-APL} at 16k widens from $+1.25$~pp on short-context \texttt{chutes} ($59.93\% \to 61.18\%$) to $+9.94$~pp on 262K coding \texttt{freeinference} ($55.18\% \to 65.12\%$). (Unlike Section~\ref{sec:milp}'s exact MILP comparison, this online gap also reflects differences between leaf-heap and $S=128$ sampled selection.)
  \item \textbf{Cross-Workload Robustness Without Tuning:} On \texttt{chutes} at 32k, every prior online baseline (\texttt{S3-FIFO}, \texttt{SIEVE}, \texttt{GDSF-C}, \texttt{RR-Evict}, \texttt{RandComp}, and fixed \texttt{Gap-Landlord}) falls below \texttt{LRU} ($66.82\%$); at 64k, \texttt{S3-FIFO}, \texttt{SIEVE}, \texttt{RR-Evict}, \texttt{RandComp}, and \texttt{Gap-Landlord} fall below \texttt{LRU} ($69.35\%$), while \texttt{GDSF-C} ties \texttt{LRU} in rounded CSR ($69.35\%$, exact $69.348\%$ vs.\ $69.353\%$) with lower \texttt{TurnP99} ($3.06\mathrm{M}$ vs.\ $3.65\mathrm{M}$). Among all evaluated online policies, only the two \texttt{Gap-APL} variants (\texttt{Gap-APL} and \texttt{Gap-APL(nG)}) strictly exceed \texttt{Radix-LRU} in CSR across all six \texttt{freeinference} and \texttt{chutes} settings (full \texttt{Gap-APL}: $61.18\%/67.09\%/69.61\%$ on \texttt{chutes}, $-28.5\%$ \texttt{TurnP99} at 16k; $+11.79$~pp CSR at \texttt{freeinference} 16k and $-39.6\%$ \texttt{TurnP99} at 64k; \texttt{Gap-APL(nG)}: $60.59\%/67.01\%/69.61\%$ on \texttt{chutes} and $+12.30$~pp CSR at \texttt{freeinference} 16k), while full \texttt{Gap-APL} beats \texttt{LRU}, \texttt{RR-Evict}, \texttt{S3-FIFO}, \texttt{SIEVE}, \texttt{RandComp}, and fixed \texttt{Gap-Landlord} on all 8 Mooncake settings. Under strict Prefix-Closure, \texttt{Radix-APL} beats \texttt{Radix-LRU} and \texttt{Radix-RR(16)} on 11/14 settings and remains within $0.52$~pp of \texttt{LRU} on \texttt{chutes} while cutting \texttt{TurnP99} by $-11.1\%$ at 16k.
  \item \textbf{Automatic $\hat{p}_{\mathrm{new}}$ Adaptation:} Under a single fixed default configuration, $\hat{p}_{\mathrm{new}}$ self-adjusts $16\times$: from $0.048$--$0.081$ on heavily polluted \texttt{freeinference} (16k), to $0.122$--$0.202$ on Mooncake, to $0.623$--$0.795$ on high-continuation \texttt{chutes}.
\end{enumerate}

\subsection{Closed-Loop Metastability (20-Seed True-CRN + No-Burst Control)}
\label{sec:closedloop}
\begin{figure*}[t]
  \centering
  \includegraphics[width=0.94\textwidth]{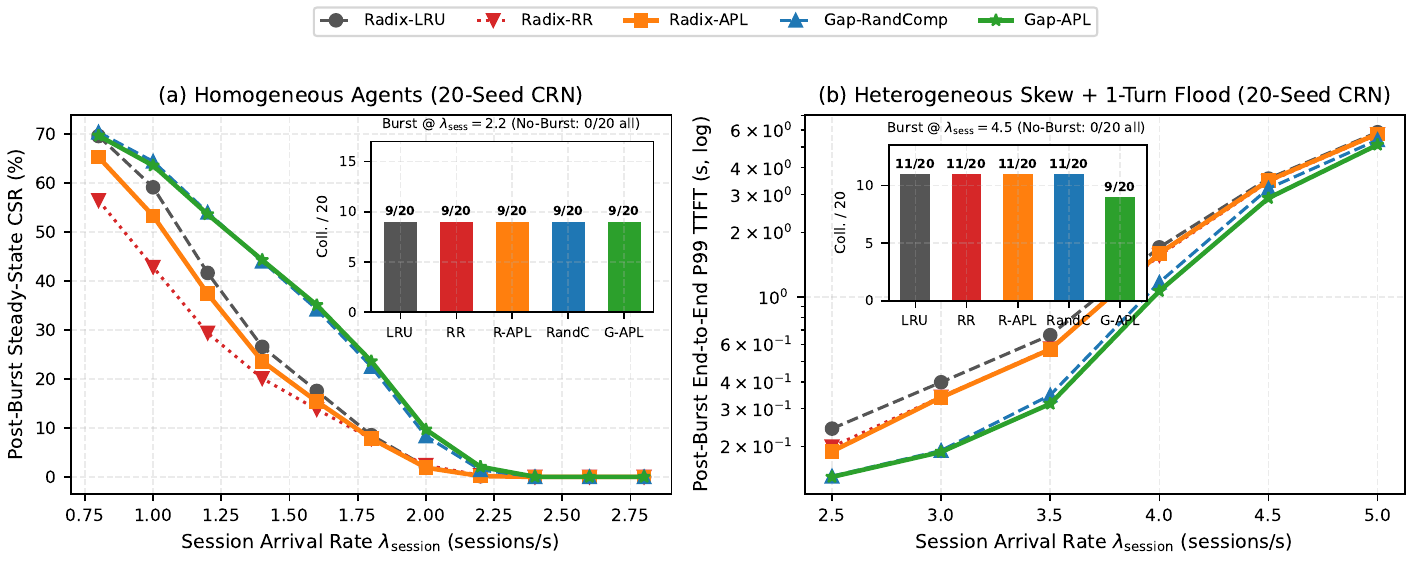}
  \caption{20-seed true-CRN (pre-generated exogenous trace) closed-loop metastability with no-burst controls (3,800 runs; exact Algorithm~\ref{alg:apl} with $S=128$ single-block sampling; collapse defined as post-burst P99 TTFT $>5\mathrm{s}$ or max queue $>50$). (a) Homogeneous agents ($\bar{T}=5.0$): no-burst collapse is $0/20$ at $\lambda_{\mathrm{session}}=2.2$~sessions/s vs.\ $9/20$ post-burst for all policies. (b) Heterogeneous skew + 1-turn floods ($\bar{T}=3.05$): at $\lambda_{\mathrm{session}}=4.5$~sessions/s (no-burst $0/20$ all), \texttt{Gap-APL} lowers collapse to $9/20$ vs.\ $11/20$ for all four baselines while cutting P99 TTFT from $3.56\mathrm{s}$ to $2.89\mathrm{s}$.}
  \label{fig:metastab}
\end{figure*}

We simulate a closed-loop FCFS prefill queue ($k=1200, \alpha=5, \beta=1, \mu_{\mathrm{FLOP}} = 6\times 10^4$/s, mean think time $Z=2.5$~s) driven by an exogenous piecewise-constant non-homogeneous Poisson \emph{session arrival rate} $\lambda_{\mathrm{session}}$ (sessions/s) across \textbf{20 paired true common-random-number (CRN) seeds} per $\lambda_{\mathrm{session}}$. To guarantee strict CRN with zero cross-policy RNG coupling, we pre-generate the entire exogenous session trace---every session's arrival timestamp (switching rate cleanly at burst boundaries $t=40, 55$~s), turn count, block lengths, and per-turn think times---once per seed before invoking any cache policy (\texttt{Gap-APL} uses exact Algorithm~\ref{alg:apl} with $S=128$ single-block sampling on an independent \texttt{policy\_rng}). Nominal steady-state turn rate is $\bar{T}\lambda_{\mathrm{session}}$ ($\bar{T} = 5.0$ on homogeneous agents; $\bar{T} = 3.05$ on the heterogeneous mix: $45\%$ 1-turn, $35\%$ 4-turn, $20\%$ 6-turn); we also report measured post-burst completed turn rate $\hat{\lambda}_{\mathrm{turn}}$ in $t \in [80, 140]$~s. Comparing a 15-second $2\times$ burst ($t \in [40, 55]$~s) against a \textbf{no-burst control} (3,800 runs total; Figure~\ref{fig:metastab}), we define persistent collapse as post-burst P99 TTFT $> 5.0$~s or max queue depth $> 50$:
\begin{itemize}
  \item \textbf{Queueing Erodes and Can Reverse \texttt{RR-Evict}'s P99 Benefit:} On homogeneous agents at $\lambda_{\mathrm{session}} = 0.8$~sessions/s (measured $\hat{\lambda}_{\mathrm{turn}} = 3.64$~turns/s), \texttt{Radix-RR}'s concave-tail compute inflation drops post-burst CSR by $-13.1$~pp below \texttt{Radix-LRU} ($56.5\%$ vs.\ $69.6\%$), raising mean TTFT by $+23.1\%$ ($0.054\mathrm{s}$ vs.\ $0.043\mathrm{s}$) and reversing end-to-end P99 TTFT to \emph{worse} than \texttt{LRU} ($0.130\mathrm{s}$ vs.\ $0.113\mathrm{s}$; median P99 $0.118\mathrm{s}$ vs.\ $0.095\mathrm{s}$). At $\lambda_{\mathrm{session}} = 1.0$--$1.2$~sessions/s ($\hat{\lambda}_{\mathrm{turn}} = 4.94$--$6.11$~turns/s), \texttt{Radix-RR} loses $12.3$--$16.3$~pp CSR and inflates mean TTFT by $+12.3\%$ to $+23.7\%$, while queueing erases its open-loop tail benefit so end-to-end P99 essentially ties \texttt{LRU} ($0.177\mathrm{s}$ vs.\ $0.177\mathrm{s}$ at $1.0$; $0.264\mathrm{s}$ vs.\ $0.267\mathrm{s}$ at $1.2$). By contrast, \texttt{Gap-APL} sustains $53.6\%$ CSR and cuts P99 TTFT by $-32\%$ to $0.180\mathrm{s}$ at $\lambda_{\mathrm{session}}=1.2$.
  \item \textbf{Burst-Triggered Metastability Confirmed by No-Burst Control:} On homogeneous agents at $\lambda_{\mathrm{session}} = 2.2$~sessions/s (nominal $11.0$~turns/s; measured $\hat{\lambda}_{\mathrm{turn}} = 11.02$ no-burst vs.\ $11.88$--$11.90$ burst), \textbf{no-burst collapse is $0/20$ ($0\%$) for all five policies} (mean TTFT $0.36$--$0.46\mathrm{s}$), jumping to $9/20$ ($45\%$) post-burst across all five policies, with \texttt{Gap-APL} retaining the highest CSR ($2.1\%$ vs.\ $0.1\%$ \texttt{LRU}) and lowest mean ($2.48\mathrm{s}$ vs.\ $2.66\mathrm{s}$) and P99 TTFT ($3.82\mathrm{s}$ vs.\ $4.00\mathrm{s}$). Under heterogeneous skew + $45\%$ single-turn floods at $\lambda_{\mathrm{session}} = 4.0$ ($\hat{\lambda}_{\mathrm{turn}} = 12.92$--$13.18$), \texttt{Gap-APL} incurs $0/20$ collapses (vs.\ $1/20$ others), $34.7\%$ CSR ($4.8\times$ \texttt{LRU}'s $7.2\%$), and $-37.5\%$ P99 TTFT ($1.06\mathrm{s}$ vs.\ $1.70\mathrm{s}$ \texttt{LRU}). At $\lambda_{\mathrm{session}} = 4.5$ (nominal $13.7$~turns/s; measured $\hat{\lambda}_{\mathrm{turn}} = 13.79$--$13.84$ no-burst vs.\ $14.96$--$15.05$ burst; Figure~\ref{fig:metastab}b), \textbf{no-burst collapse is $0/20$ for all five policies}; post-burst, \texttt{Gap-APL} lowers collapse to \textbf{$9/20$ ($45\%$)} vs.\ $11/20$ ($55\%$) for all four other policies, retaining $15.0\%$ CSR ($12.0\times$ \texttt{LRU}'s $1.3\%$) and the lowest mean ($1.58\mathrm{s}$ vs.\ $2.24\mathrm{s}$ \texttt{LRU}) and P99 TTFT ($2.89\mathrm{s}$ vs.\ $3.56\mathrm{s}$ \texttt{LRU}; median $2.84\mathrm{s}$ vs.\ $4.17\mathrm{s}$).
\end{itemize}

\subsection{Adversarial Verification and Component Ablations}
\label{sec:ablation}
\begin{figure*}[t]
  \centering
  \includegraphics[width=0.98\textwidth]{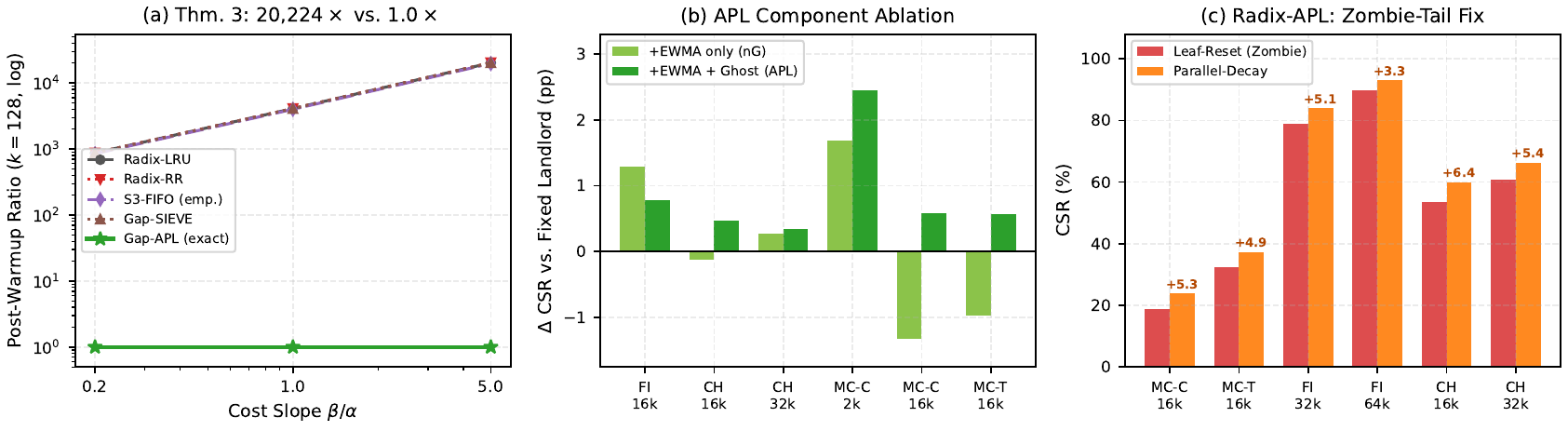}
  \caption{(a) Exact Theorem~\ref{thm:lower} post-warmup verification at $k=128$ (\texttt{Gap-APL} uses exact min-heap Algorithm~\ref{alg:apl}; \texttt{S3-FIFO} measured empirically). (b) 3-stage component ablation ($\Delta$ CSR vs.\ fixed $m\equiv 1$ \texttt{Gap-Landlord}, $S=128$ batched): EWMA suppresses floods while ghost rescue eliminates over-filtering. (c) Parallel-Decay eliminates the Zombie-Tail Effect in \texttt{Radix-APL} ($+3.3$ to $+6.4$~pp).}
  \label{fig:adv}
\end{figure*}

\paragraph{Exact Theorem~3 Verification (Figure~\ref{fig:adv}a).}
Running Theorem~\ref{thm:lower}'s branching tree at $k=128$ across $\beta/\alpha \in \{0.2, 1.0, 5.0\}$ ($P=40$ phases, reporting post-warmup steady-state ratios, which equal the asymptotic empty-cache ratios as $P\to\infty$; full-sequence ratio including $C_{\mathrm{cold}}=30{,}368\alpha$ is $27.6\times$ at $P=40$) matches $\frac{k}{2} + \frac{\beta}{4\alpha}k(k-2)$ to $0.00\%$ error: \texttt{Radix-LRU}, \texttt{Radix-RR}, and multi-block pinned \texttt{Gap-SIEVE} reach \textbf{870.4$\times$}, \textbf{4,096.0$\times$}, and \textbf{20,224.0$\times$}. Empirically, \texttt{S3-FIFO} reaches \textbf{19,726.5$\times$} at $k=128, \beta/\alpha=5$, whereas exact-min \texttt{Radix-Landlord} and exact-min \texttt{Gap-APL} (running the exact Algorithm~\ref{alg:apl} credit rule on a min-heap) both sit strictly invariant at \textbf{1.0$\times$} (\texttt{Gap-Landlord}: $2.0\times$). Across 1,200 randomized red-team prefix-tree workloads ($k=64, \alpha=\beta=1$) evaluated by cost relative to the approximate offline baseline \texttt{Gap-BeladyComp} (\texttt{BeladyC*}), \texttt{Gap-APL} ranks \textbf{\#1 in mean ratio ($1.54\times$)} and \textbf{ties \texttt{Gap-Landlord} for \#1 in worst-case ratio ($11.75\times$)} vs.\ \texttt{Gap-Landlord} ($1.67\times$/$11.75\times$), \texttt{RandComp} ($1.62\times$/$14.08\times$), \texttt{S3-FIFO} ($2.07\times$/$34.40\times$), \texttt{Radix-LRU} ($2.50\times$/$34.59\times$), and \texttt{SIEVE} ($2.37\times$/$171.25\times$). (Because \texttt{BeladyC*} has cost $\ge \mathrm{OPT}_{\mathrm{GT}}$, ratios relative to \texttt{BeladyC*} are lower bounds on ratios relative to exact $\mathrm{OPT}_{\mathrm{GT}}$.)

\paragraph{3-Stage \texttt{APL} Component Ablation \& Ghost-Rescue Tradeoff (Figure~\ref{fig:adv}b).}
To isolate where \texttt{Gap-APL}'s gains originate---and when ghost feedback helps versus hurts---we evaluated fixed-multiplier \texttt{Gap-Landlord} ($m \equiv 1$, $S=128$) across all 14 production benchmarks:
\begin{itemize}
  \item \textbf{Fixed Landlord ($m\equiv 1$)} captures depth weighting but still falls below \texttt{LRU} on \texttt{chutes} 32k ($66.74\% < 66.82\%$) and 64k ($69.34\% < 69.35\%$) and trails on single-turn floods (\texttt{freeinference} 16k: $64.33\%$; \texttt{MC-Conv} 2k: $3.87\%$).
  \item \textbf{Adding EWMA without ghost (\texttt{Gap-APL(nG)})} strongly suppresses single-turn pollution ($+1.30$~pp on \texttt{freeinference} 16k; $+1.69$~pp on \texttt{MC-Conv} 2k; $+1.48$~pp on \texttt{MC-Tool} 2k), but can over-filter returning sessions at larger capacities ($-1.32$~pp on \texttt{MC-Conv} 16k; $-0.97$~pp on \texttt{MC-Tool} 16k; $-0.12$~pp on \texttt{chutes} 16k).
  \item \textbf{Adding bounded ghost rescue (\texttt{Gap-APL})} trades a modest cost on tight, flood-heavy caches for uniform cross-regime protection: on \texttt{freeinference} 16k, occasional ghost rescues slow $\hat{p}_{\mathrm{new}}$'s downward adaptation so both \texttt{Gap-APL(nG)} ($65.63\%$/$163.0\mathrm{M}$) and \texttt{RandComp} ($65.39\%$/$166.6\mathrm{M}$) dominate full \texttt{Gap-APL} ($65.12\%$/$169.2\mathrm{M}$) on both CSR and \texttt{TurnP99}. At \texttt{MC-Conv} 4k, \texttt{Gap-APL(nG)} likewise beats full \texttt{Gap-APL} on both metrics ($10.56\%$/$9.6\mathrm{k}$ vs.\ $9.88\%$/$10.1\mathrm{k}$), whereas at \texttt{MC-Tool} 4k it trades higher CSR ($24.99\%$ vs.\ $24.34\%$) for slightly worse \texttt{TurnP99} ($3.6\mathrm{k}$ vs.\ $3.5\mathrm{k}$), and \texttt{RandComp} trails full \texttt{Gap-APL} in CSR at both 4k points. Conversely, on high-continuation and larger-capacity workloads, ghost rescue eliminates EWMA over-filtering ($+1.91$~pp on \texttt{MC-Conv} 16k; $+1.54$~pp on \texttt{MC-Tool} 16k; $+0.60$~pp on \texttt{chutes} 16k), enabling full \texttt{Gap-APL} to strictly beat \texttt{Gap-Landlord} on \textbf{14/14} configurations and \texttt{LRU} on \textbf{14/14} configurations.
\end{itemize}

\paragraph{Eliminating the Zombie-Tail Effect (Figure~\ref{fig:adv}c).}
In \texttt{Radix-APL}, resetting a parent's credit to $L_{\mathrm{clk}} + m\cdot c(d)$ on child eviction causes dead $L$-block trajectories to linger for $\Theta(L^2)$ clock ticks. Parallel-Decay removes this pathology and recovers \textbf{+3.3 to +6.4~pp} CSR across all four traces.

\section{Related Work and Limitations}
\label{sec:related}
\paragraph{Related Work.}
Classical weighted caching introduced \texttt{GreedyDual}/\texttt{Landlord}~\cite{young1994greedydual,young2002landlord} (establishing cost-independent $k$-competitiveness for single-item requests) and \texttt{GDSF}~\cite{cao1997gdsf}, while modern $O(1)$ caches introduced \texttt{S3-FIFO}~\cite{yang2023s3fifo} and \texttt{SIEVE}~\cite{zhang2024sieve}. In LLM serving, vLLM~\cite{kwon2023vllm}, SGLang~\cite{zheng2024sglang}, Mooncake~\cite{qin2025mooncake}, and Alibaba's study~\cite{wang2025kvcachewild} established prefix caching at scale. Two closely related predictive/utility-aware systems are \textbf{Marconi}~\cite{pan2025marconi} (which combines reuse likelihood and recomputation savings for hybrid-LLM prefix admission and eviction) and \textbf{LPC}~\cite{yang2025lpc} (which trains a lightweight session-continuation predictor over conversation content to guide eviction). Compared to \texttt{Marconi} and \texttt{LPC}, \texttt{APL} uses no content model or workload-specific tuning---relying solely on a 2-float online reuse-rate feedback loop plus bounded ghost rescue---while providing a formal cost-independent competitive ratio under multi-block pinning. Closest to our setting are \texttt{PrefixSim}~\cite{liu2026fancyeviction} (which introduced weighted offline ILPs, \texttt{PartialNode RandomCompute}, and shallow-first eviction in modified vLLM), \texttt{AsymCache}~\cite{shi2026asymcache} (MSA non-contiguous reuse kernels), \texttt{RR-Evict}~\cite{pan2026rrevict} (tail-chunk round-robin eviction), and Huang and Liu~\cite{huang2026bursts} (real-engine metastable degradation). Our distinct theoretical contributions are: (i) the tight $\Theta(1+\rho(L))$ offline-optimal Price of Prefix-Closure (Theorem~\ref{thm:closure}), (ii) the exact concave-tail vs.\ convex-head quantitative conservation law (Theorem~\ref{thm:convexity}), and (iii) per-policy quadratic lower bounds alongside multi-block pinned adaptive Landlord competitiveness (Theorems~\ref{thm:lower}--\ref{thm:upper}).

\paragraph{Limitations.}
First, Theorem~\ref{thm:upper} covers exact-minimum \texttt{Gap-APL}, whereas our 1.26B-block evaluation uses $S=128$ sampling (and \texttt{APL} relies on fixed default constants $\eta, r_{\min}, M_{\max}$ rather than being strictly constant-free). Second, our production benchmark evaluates single-tier HBM caching via \texttt{PrefixSim}'s cost model; realizing Regime~II gains in end-to-end serving requires low-overhead MSA kernels~\cite{shi2026asymcache} and direct engine integration alongside \texttt{PartialNode RandomCompute}. Third, our GPU fidelity check evaluates one 2048-token prompt's next-token logits in 4-bit/\texttt{bf16} rather than full multi-turn generation benchmarks; extending the Price of Prefix-Closure to multi-tier HBM--DRAM--SSD hierarchies (where I/O cost is depth-independent while recomputation grows with $d$) remains exciting future work.

\section{Conclusion}
\label{sec:conclusion}
Under Transformer depth-linear prefill cost $c(d)=\alpha+\beta d$, enforcing prefix-closure imposes an unavoidable, tight $\Theta(1+\rho(L))$ worst-case offline recomputation tax even for omniscient oracles (zero at $\beta=0$, with worst-case bounds growing linearly in $\rho(L)$ and non-cold penalties rising empirically across $\beta/\alpha$ on all three tested production slices), while concave suffix recomputation explains \texttt{Tail-RR}'s aggregate compute penalty and why closed-loop queueing can erase or reverse its open-loop P99 gain. Pairing these laws with \texttt{Adaptive-Prefix-Landlord} yields cost-independent theoretical competitiveness and state-of-the-art cross-workload compute savings across 1.26 billion real production KV block accesses.

{\small
\bibliographystyle{plain}
\bibliography{references}
}
\end{document}